%% file: main-sp27.tex
\documentclass[conference,compsoc]{IEEEtran}
\IEEEoverridecommandlockouts
\makeatletter
\newcommand{\linebreakand}{\end{@IEEEauthorhalign}\hfill\mbox{}\par\mbox{}\hfill\begin{@IEEEauthorhalign}}
\makeatother
\input{meta/lstcustom}

\input{meta/algorithmstyle}
\input{meta/package}


\usepackage{shortcuts}
\usepackage{fontawesome5}

\newcommand{\blackding}[1]{\ding{\numexpr181+#1\relax}}

\usetikzlibrary{shadows,calc}
\newcommand{\steplinewidth}{0.8pt}
\newcommand{\stepline}{\bgroup\color{black}\ifdim\ULdepth=\maxdimen\settodepth\ULdepth{(j}\advance\ULdepth.4pt\fi\markoverwith{\kern.15em\smash{\vtop{\kern\dimexpr\ULdepth-0.3pt\relax\hrule height \steplinewidth width .3em}}\kern.15em}\ULon}
\newcommand*{\stepmark}[1]{\tikz[baseline={([yshift=-0.4pt]char.base)}]{\node[shape=circle, fill=black, inner sep=0.5pt, text=white, font=\sffamily\bfseries\tiny, drop shadow={shadow xshift=0.35pt, shadow yshift=-0.35pt, opacity=0.45}] (char) {#1};}}
\makeatletter
\lst@Key{countblanklines}{true}[t]{\lstKV@SetIf{#1}\lst@ifcountblanklines}
\lst@AddToHook{OnEmptyLine}{\lst@ifcountblanklines\else\addtocounter{lstnumber}{-1}\fi}
\newif\iflsthalfgap
\newcommand{\lsthalf}[1][0.8]{\gdef\lsthalfamt{#1}\global\lsthalfgaptrue}
\lst@AddToHook{OnEmptyLine}{\iflsthalfgap\global\lsthalfgapfalse\vspace{-\lsthalfamt\baselineskip}\fi}
\makeatother
\newcommand{\tool}{\textsc{Argot}}
\newcommand{\amazon}[1]{\textcolor{black}{#1}}
\newcommand{\amazonSecond}[1]{\textcolor{black}{#1}}
\newcommand{\anonmodel}{\textsc{Model X}}

\ifCLASSOPTIONcompsoc
  \usepackage{cite}
\else
  \usepackage{cite}
\fi
\ifCLASSINFOpdf
\else
\fi
\begin{document}
\title{\amazon{\textsc{Argot}: Detecting Zero-Day Vulnerabilities via Natural-Language \\Intermediate Representation}}

\author{
\IEEEauthorblockN{Zhijie Liu\IEEEauthorrefmark{1}}
\IEEEauthorblockA{\textit{The Ohio State University}\\
liu.13062@osu.edu}
\and
\IEEEauthorblockN{Xinyou Huang\IEEEauthorrefmark{1}}
\IEEEauthorblockA{\textit{The Ohio State University}\\
huang.6220@osu.edu}
\and
\IEEEauthorblockN{Linxi Jiang}
\IEEEauthorblockA{\textit{The Ohio State University}\\
jiang.3002@osu.edu}
\linebreakand
\IEEEauthorblockN{Haotian Luo}
\IEEEauthorblockA{\textit{The Ohio State University}\\
luo.1684@osu.edu}
\and
\IEEEauthorblockN{Zhiqiang Lin}
\IEEEauthorblockA{\textit{The Ohio State University}\\
lin.3021@osu.edu}
\thanks{\IEEEauthorrefmark{1}Equal contribution.}}

\maketitle

\input{secs/abstract}

% \begin{IEEEkeywords}
% Binary Code Intelligence, BCSA, LLM
% \end{IEEEkeywords}


% \fi
\IEEEpeerreviewmaketitle

\input{secs/introduction}
\input{secs/preliminary}

\input{secs/methodology}

\input{secs/evaluation}
\input{secs/discussion}
\input{secs/relatedwork}

\input{secs/conclusion}

% \newpage


\ifCLASSOPTIONcompsoc
  \section*{Acknowledgments}
\else
  \section*{Acknowledgment}
\fi

This work was conducted as part of the Amazon Nova AI Challenge, which provided funding and AWS compute credits to participating university teams. The study design, model selection, analysis, and the decision to publish were made independently by the authors.

\section*{\amazon{Ethical Considerations}}
\amazon{\tool{} is designed to help developers find and fix vulnerabilities before attackers do.
We ran every proof of concept only against local builds in isolated containers.
We privately reported every finding to the affected developers and do not disclose the details of any vulnerability before it is fixed.
Before releasing \tool{} or the vNLIR database, we will review the release for potential misuse.}



%\bibliographystyle{IEEEtran}
%\normalem

\normalem

\bibliographystyle{IEEEtran}
\bibliography{refs/refs.bib}

\appendices
\input{secs/appendix}

\end{document}

%% file: meta/lstcustom.tex
\usepackage{color}
\usepackage{etoolbox}
\usepackage{listings}
\usepackage[T1]{fontenc}

\newcommand{\lstfontfamily}{\ttfamily}

\definecolor{darkviolet}{rgb}{0.5,0,0.4}
\definecolor{darkgreen}{rgb}{0,0.4,0.2} 
\definecolor{darkblue}{rgb}{0.1,0.1,0.9}
\definecolor{darkgrey}{rgb}{0.5,0.5,0.5}
\definecolor{lightblue}{rgb}{0.4,0.4,1}

\definecolor{stringColor}{rgb}{0.16,0.00,1.00}
\definecolor{annotationColor}{rgb}{0.39,0.39,0.39}
\definecolor{keywordColor}{rgb}{0.50,0.00,0.33}
\definecolor{commentColor}{rgb}{0.25,0.50,0.37}
\definecolor{javadocColor}{rgb}{0.25,0.37,0.75}
\definecolor{jTagColor}{rgb}{0.50,0.62,0.75}
\definecolor{eTagColor}{rgb}{0.50,0.62,0.75}
\definecolor{lineNumberColor}{rgb}{0.47,0.47,0.47}

\def\jTags{@author, @deprecated, @exception, @param, @return, @see, @serial, @serialData, @serialField, @since, @throws, @version}

\def\jAnnotations{
    classoffset=1,
    morekeywords={@Override, @Deperecated, @SuppressWarnings, @Retention, @Documented, @Target, @Inherited},
    keywordstyle=\color{annotationColor},
    classoffset=0
}

\def\eTags{FIXME, TODO, XXX}

\newrobustcmd{\markupJavadocs}[1]{%
\edef\mytok{\the\lst@token}%
{\color{javadocColor}%
\expandafter\docsvlist\expandafter{\jTags}%
\expandafter\docsvlist\expandafter{\eTags}%
#1}%
}%

\newrobustcmd{\markupComments}[1]{%
\edef\mytok{\the\lst@token}%
{\color{commentColor}%
\expandafter\docsvlist\expandafter{\eTags}#1}%
}%

\lstdefinestyle{eclipse}{
  basicstyle={\lstfontfamily},
  emphstyle=\bfseries,
  keywordstyle=\color{keywordColor}\bfseries,
  commentstyle=\markupComments,
  stringstyle=\color{stringColor},
  numberstyle=\color{lineNumberColor}\lstfontfamily,
  morecomment=[s][\markupJavadocs]{/**}{*/}, % For Javadoc comments
  showstringspaces=false,
  numbers=left,
}

\lstdefinestyle{black}{
  basicstyle=\small\lstfontfamily,
  numbers=left,
  columns=fullflexible,
  breaklines=true,
  mathescape=true,
  escapechar=\#,
  tabsize=4,
  frame=lines,
  showstringspaces=false
}

\lstdefinestyle{seminar}{
  basicstyle=\small\ttfamily,
  numbers=left,
  breaklines=true,
  mathescape=true,
  escapechar=\#,
  tabsize=4,
  showstringspaces=false
}

\expandafter\lstset\expandafter{\jAnnotations}

%% file: meta/algorithmstyle.tex
\usepackage{algorithm2e}
\usepackage{xcolor}

\SetAlFnt{\footnotesize}

\SetCommentSty{xCommentSty}

\LinesNumbered
\SetSideCommentRight
\DontPrintSemicolon
\RestyleAlgo{algoruled}

\usepackage{siunitx}
\usepackage[autolanguage]{numprint}

\newcommand*\np[2][z]{%\textcolor{red}{%
\ifx z#1%
$\numprint{#2}$%
\else%
$\numprint[#1]{#2}$%
\fi\xspace%
}

\usepackage{fp}
\newcommand{\ShowAbsoluteNumber}[1]{%
\ifnum #1<10%
{\hspace*{0pt}#1}%
\else%
\ifnum #1<100%
{\hspace*{0pt}#1}%
\else%
\ifnum #1<1000%
{\hspace*{0pt}#1}%
\else%
{\numprint{#1}}%
\fi%
\fi%
\fi%
}

\newcommand{\ShowPercentage}[2]{%
\FPeval\percentage{round(#1/#2*100,0)}%
\FPeval\percentageOneDecimal{round(#1/#2*100,1)}%
\ifnum \percentage=0%
{\np[\%]{\FPprint{percentageOneDecimal}}}%
\else%
\ifnum \percentage<10%
{\np[\%]{\FPprint{percentageOneDecimal}}}%
\else%
{\np[\%]{\FPprint{percentageOneDecimal}}}%
\fi%
\fi%
\xspace
}
\newlength\BARSIZE  
\newcommand{\inlinechart}[2]{%
\FPeval{\BLACKBARSIZE}{#1/#2}\textcolor{black!80}{\rule{\BLACKBARSIZE\BARSIZE}{1.6ex}}%
\FPeval{\BLACKBARSIZE}{1 - (#1/#2)}\textcolor{black!10}{\rule{\BLACKBARSIZE\BARSIZE}{1.6ex}}%
}

\newcommand*\percent[3][v]{%
\ifx q#1%
    \np{#2}/\np{#3}(\ShowPercentage{#2}{#3})\else%
\ifx p#1%
    \np{#2}(\ShowPercentage{#2}{#3})\else%
\ifx c#1%
    \inlinechart{#2}{#3}%
\else%
    \np{#2}%
    \ifx r#1%
        /\np{#3}%
    \fi%
    \hspace*{0.5ex}(\ShowPercentage{#2}{#3}) %
    \inlinechart{#2}{#3}%
    \xspace
\fi\fi\fi%
}

%% file: meta/package.tex
\usepackage{hyperref}
\usepackage{color}
\usepackage{url}
\usepackage[most]{tcolorbox}
\usepackage{balance}
\usepackage{makecell}
\usepackage{verbatim}
\usepackage{ulem}
\usepackage{mdframed}
\usepackage{lipsum}
\usepackage{amsmath}
\usepackage{amssymb}
\usepackage{amsfonts}
\usepackage[font=small]{caption}
\usepackage{ifpdf}
\usepackage{graphicx}
\usepackage{wrapfig}
\usepackage{colortbl}
\usepackage{wasysym}

\usepackage{pifont}% http://ctan.org/pkg/pifont

\usepackage{algorithmic}
\usepackage{array}

\usepackage{caption}
\usepackage{multirow}
\usepackage{float}
\usepackage{mwe}
\newcommand{\code}[1]{\texttt{#1}}

\usepackage{url}
\usepackage{subfigure}
\usepackage{tikz}
\usepackage{xcolor}

\usepackage{booktabs,caption}  % fixltx2e
\usepackage[flushleft]{threeparttable}

 \usepackage{enumitem}

\hypersetup{
 colorlinks=true,
 linkcolor=blue,
 citecolor=blue,
 filecolor=black,
 urlcolor=black,
 pdfauthor = {},
 pdftitle = {},
 pdfkeywords = {}
}

%% file: secs/abstract.tex
\begin{abstract}
Large language model (LLM) agents are reshaping automated vulnerability discovery, as they can understand code semantics to audit like human experts.
However, existing LLM-based approaches are less capable of flexibly applying their security knowledge and reasoning to target repositories, leaving many sophisticated vulnerabilities undetected.

In this paper, we propose \textsc{Argot}, a new paradigm for agentic vulnerability discovery.
Specifically, \textsc{Argot} introduces a natural-language intermediate representation (NLIR) that unifies known vulnerabilities and the repository context to guide the entire discovery process.
On this unified layer, \textsc{Argot} bridges concrete program semantics with general vulnerability knowledge, so that agents can adapt their reasoning to diverse vulnerability scenarios, construct new attack chains, and uncover sophisticated vulnerabilities overlooked by existing approaches.
\amazon{Evaluated on 100 popular open-source repositories, \textsc{Argot} detects hundreds of previously unknown vulnerabilities, which we have reported to their developers, and consistently outperforms state-of-the-art approaches across backbone models.}
\amazon{With Claude Opus 5, it also detects more vulnerabilities than \anonmodel{}, a leading cybersecurity model, on a subset of 30 repositories.}
\looseness=-1
\end{abstract}

%% file: secs/introduction.tex
\section{Introduction}\label{sec:introduction}

\amazonSecond{Large language model (LLM) agents are reshaping automated vulnerability discovery~\cite{Guo0XS025, lin2026specauditor, liu2026bacagent}.}
Unlike traditional static analyzer-based approaches~\cite{avgustinov2016ql, codeql, semgrep}, which rely on manually crafted, rigid rules to find vulnerabilities, agents can autonomously read code and understand its semantics, and thereby audit it like human experts, with greater flexibility and generalizability~\cite{yang2024swe, lin2026specauditor, liu2026towards}.
\amazonSecond{This overturns the traditional paradigm of vulnerability discovery and greatly increases its productivity.}
\looseness=-1

Existing approaches mainly fall into three categories, yet all of them face fundamental limitations.
Some approaches use LLMs to generate detection rules from known vulnerabilities~\cite{WangLDN26, wu2026history, li2026automatically}.
However, such rules are fixed to the form of the vulnerabilities that they are derived from, so they miss vulnerabilities of other forms.
Other approaches retrieve the knowledge of known vulnerabilities and let LLMs judge whether code is vulnerable~\cite{zhu2026vulinstruct, clear2026, du2026vul}.
However, these approaches usually check whether each function alone is vulnerable, so they miss vulnerabilities that arise only when several harmless functions work together.
More recent approaches go further and let LLM agents explore the repository on their own~\cite{anthropic2026claudecode, anthropic2025securityreviewrepo, openai2025aardvark, Guo0XS025, liu2026bacagent}.
Although the LLMs behind these agents are trained on enormous vulnerability knowledge, the agents are less capable of applying this knowledge adaptively and flexibly, much like students who have learned the material without fully mastering it.
\amazonSecond{As a result, they miss vulnerabilities that require both a deep understanding of code logic and a flexible use of vulnerability knowledge.}
\looseness=-1

These limitations stem from two core challenges of LLM-based vulnerability detection.
First, how to organize vulnerability knowledge so that agents can apply it flexibly (C1).
Vulnerability records describe each vulnerability as a whole and in terms of its own project~\cite{guo2022detecting, dong2019towards}, so existing approaches either freeze this knowledge into fixed rules, match it as a whole against single functions, or leave it implicit in LLMs.
Second, how to guide agents on where to look (C2).
A repository can contain millions of lines of code, while a vulnerability usually involves only a few pieces of code scattered across files, which agents exploring on their own easily miss~\cite{liu2024lost, hsieh2024ruler}.
\looseness=-1

In this paper, we propose \tool{}, which introduces a natural-language intermediate representation (NLIR), a novel intermediate layer that unifies the knowledge of known vulnerabilities and of the target repository in natural language (NL), supporting agents in taking the last step of vulnerability detection.
\tool{} builds on two insights.
First, NL runs through both software development and vulnerability management~\cite{nuseibeh2000requirements, cve, ghsa}, and LLMs natively read and write it.
Both kinds of knowledge can thus be unified on one NL layer, where matching the functionalities of the repository with those of known vulnerabilities tells agents where to look.
Second, a vulnerability is usually triggered through a few core steps~\cite{capec}, and zero days often reuse the core steps of related known vulnerabilities~\cite{google2023ups, snyk2018zipslip, yamaguchi2012generalized, bigsleep2024naptime, PhamNNN10, abs-2605-20051}.
By reusing, transforming, and combining these steps, and inventing new ones, based on a deep understanding of the repository, agents can form targeted hypotheses of attack chains and link seemingly unrelated code into sophisticated vulnerabilities.
\looseness=-1

In light of these insights, we design and implement this approach as follows:
to address C1, we design the vulnerability NLIR (vNLIR), a structured description that pairs the region of interest (ROI) of a known vulnerability, i.e., the functional area in which it resides, with the partially ordered steps through which it forms and is triggered, both free of project details (\S\ref{sec:vulnerability-representation}).
The ROI serves as an index, so the vNLIRs relevant to a target can be retrieved before any flaw is known there, and each step is self-contained, so agents can reuse, transform, and combine steps across projects and languages.
An agent generates each vNLIR from a vulnerability record together with its patch or advisory and the affected code, and we build a database of 59,896 vNLIRs from NVD~\cite{nvd}.
To address C2, we map the target repository into a repository NLIR (rNLIR), which summarizes the functionality of every file and module from the bottom up along the directory tree, supporting a comprehensive analysis of the functionalities of the repository (\S\ref{sec:repository-nlir}).
Adaptive bridging then splits coarse summaries into finer functionalities that span several files and rewrites them in general terms to retrieve matching vNLIRs (\S\ref{sec:adaptive-bridging}).
Only the functionalities that match vNLIRs, i.e., those that resemble functionalities vulnerable elsewhere, are analyzed in depth, which directs the effort of agents to the code most likely to be vulnerable.
For each of them, an analyzer agent composes attack chains referencing the steps of the matched vNLIRs, and a validator agent further confirms each finding with a proof of concept (PoC) against a production build of the target (\S\ref{sec:agentic-analysis}).
\looseness=-1

We evaluate \tool{} on 100 popular open-source repositories in ten languages, with about 0.8 million lines of code on average, including web applications, AI projects, and third-party libraries and command-line tools.
\amazon{With Claude Sonnet 5~\cite{anthropic2026sonnet5}, \tool{} detects 443 potential zero days with a precision of 87.72\%, 5.27 and 2.91 times as many as Claude Code with the same model and MoCQ, respectively.}
\amazon{On a subset of 30 repositories, it already achieves performance comparable to a leading cybersecurity model (\anonmodel{}), detecting 139 potential zero days (vs.\ 136) with fewer false positives (24 vs.\ 44).}
\amazon{With Claude Opus 5~\cite{anthropic2026opus5}, \tool{} detects 40.4\% more potential zero days than \anonmodel{} on this subset, and even the lightweight GPT 5.6 Luna~\cite{openai2026gpt56} can approach it (111 vs.\ 136).}
\amazon{We have responsibly reported all 618 potential zero days detected by \tool{} with the three models to the developers, 73 of which have been confirmed and 21 assigned CVE identifiers so far.}
\looseness=-1

\smallskip
\noindent \textbf{Contributions.} We make the following contributions:
\begin{itemize}[leftmargin=*]
    \item \textbf{Novel Approach.} We propose \tool{}, a new approach for agentic vulnerability discovery that unifies known vulnerabilities and target code on one NL layer, on which agents compose new attack chains referencing the steps of known vulnerabilities to detect zero days.
    \item \amazon{\textbf{System and Infrastructure.} We implement \tool{}, including the vNLIR and its generation, a database of 59,896 vNLIRs costing \$68.2K, the rNLIR with adaptive bridging, and agents that analyze each matched functionality and validate their findings with PoCs.}
    \looseness=-1
    \item \textbf{Extensive Evaluation.} \amazon{We evaluate \tool{} with three backbone models on 100 real-world repositories against representative approaches of all three categories and \anonmodel{}, with a total experimental cost of about \$381K.} The results show the strong performance of \tool{}. \amazon{With Opus 5, it outperforms \anonmodel{} on a subset, and with all three models, it detects 618 potential zero days.}
\end{itemize}

%% file: secs/preliminary.tex
\section{Motivation and Overview}\label{sec:preliminary}

\looseness=-1

\begin{figure}[t]
    \centering
    \includegraphics[width=\columnwidth]{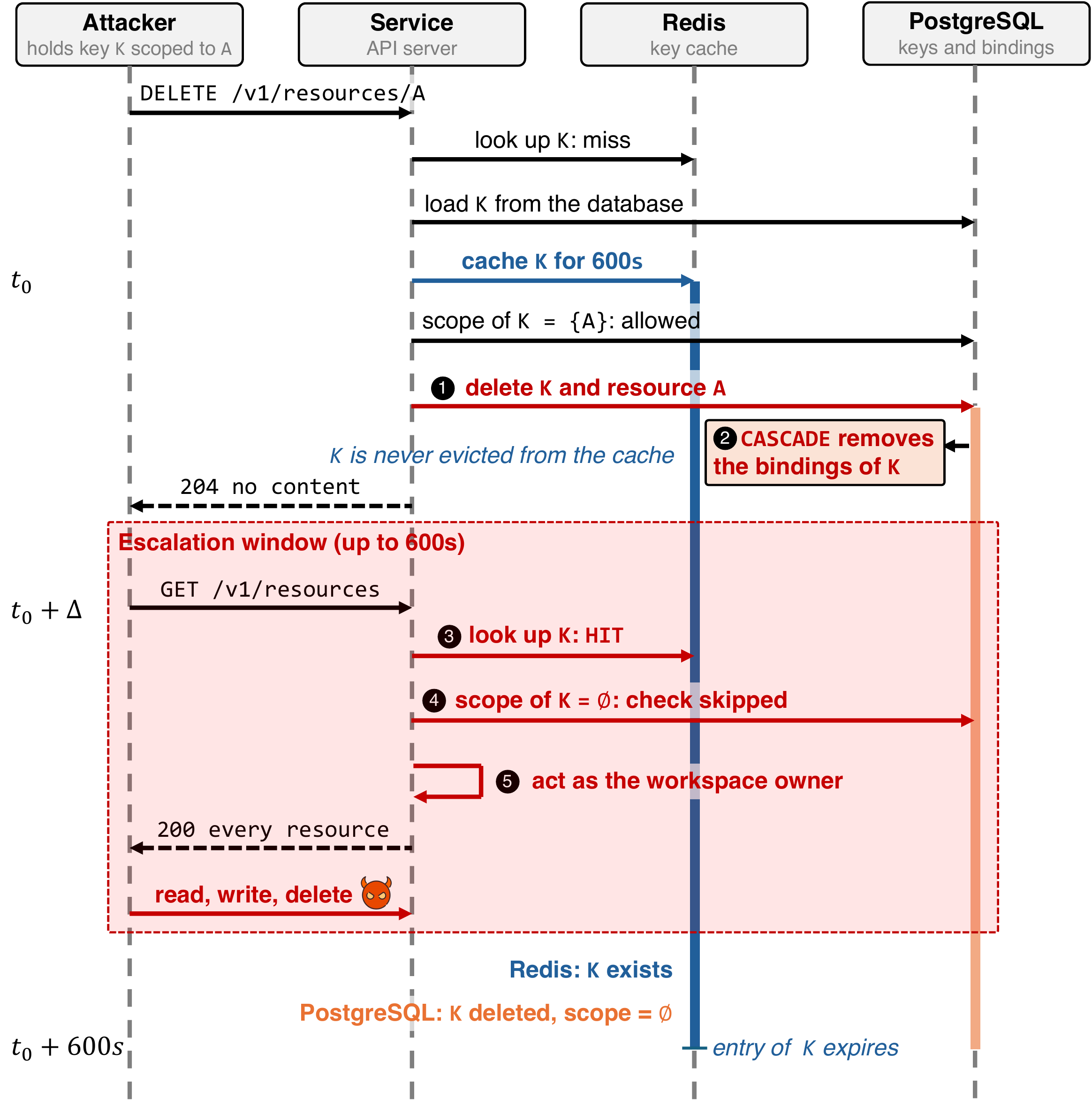}
    \caption{The attack that escalates a restricted key to the privileges of the workspace owner. 
    }
    \label{fig:motivation-example}
\end{figure}

\subsection{Motivating Example}\label{sec:motivation-example}\label{sec:motivating-vulnerability}

\amazon{The vulnerability resides in a widely used open-source platform for building LLM applications, written in \code{Python}.}
\amazon{It has been confirmed and fixed by the developers.}
External applications access the resources of a workspace on this platform through API keys.
Every request with a key runs with the privileges of the workspace owner.
To restrict a key, an administrator can bind it to specific resources, which form the scope of the key, and requests from the key to resources outside its scope are then rejected.
A key with an empty scope is unrestricted.
The zero day lets an attacker who holds a restricted key gain the full privileges of the workspace owner, i.e., read, write, and delete every resource in the workspace.
Counterintuitively, the attacker gains these privileges by getting the key deleted.
\looseness=-1

\newcommand{\lstann}[1]{\makebox[0pt][l]{\raisebox{-1.45\baselineskip}[0pt][0pt]{\sffamily\itshape\color{red!75!black}#1}}}
\newcommand{\lsthl}{\rlap{\color{red!15}\rule[-0.3\baselineskip]{\linewidth}{\baselineskip}}}
\newcommand{\lstfile}[2][1.02]{\makebox[0pt][l]{\raisebox{#1\baselineskip}[0pt][0pt]{\sffamily\fontsize{6.5pt}{7pt}\selectfont\color{gray!85!black}#2}}}
\newif\iflstnonum
\newcommand{\lstnumfmt}[1]{\iflstnonum\else#1\fi}
\newcommand{\lstannbox}[1]{\makebox[0pt][l]{\raisebox{-2.9\baselineskip}[0pt][0pt]{\setlength{\fboxsep}{1.2pt}\setlength{\fboxrule}{0.6pt}\fcolorbox{black}{red!25}{\sffamily #1}}}}
\begin{lstlisting}[float=t, language=Python, basicstyle=\scriptsize\ttfamily, keywordstyle=\color{green!45!black}\bfseries, emph={delete_resource,delete_keys_scoped_only_to,authorize,keys_scoped_only_to,execute,delete,where,in_,ForeignKey,authenticate,get,fetch_key_with_single_flight,get_bound_resource_ids,find_member,run_as}, emphstyle=\color{blue!75!black}, emph={[2]Key,KeyBinding,KeyCache,Base,Forbidden}, emphstyle={[2]\color{violet!75!black}}, stringstyle=\color{orange}, commentstyle=\color{gray}, numbers=left, numberblanklines=false, countblanklines=false, showlines=true, numberstyle=\scriptsize\color{black}\lstnumfmt, numbersep=6pt, xleftmargin=1.6em, frame=shadowbox, rulecolor=\color{black}, rulesepcolor=\color{blue!15}, columns=fullflexible, keepspaces=true, breaklines=true, postbreak={}, showstringspaces=false, escapechar=!, caption={Code involved in the attack of Fig.~\ref{fig:motivation-example}. Each marked line corresponds to the step with the same number in Fig.~\ref{fig:motivation-example}.}, label={lst:motivation-code}]
!\lsthalf!!\textbf{Request 1:} DELETE /v1/resources/A with K!

!\lstfile{api/services/resource\_service.py}!def delete_resource(db, resource_id):
!\lsthalf!    delete_keys_scoped_only_to(db, resource_id)!\tikz[remember picture,overlay]\coordinate (mcA);!

!\lstfile{api/repositories/key\_bindings.py}!def delete_keys_scoped_only_to(db, resource_id):!\tikz[remember picture,overlay]\coordinate (mcB);!
    orphans = keys_scoped_only_to(db, resource_id)
    if orphans:
!\lsthl!        !\lstann{$\hookrightarrow$ the cache entry of \texttt{K} is never evicted on this path}\stepline{db.delete(Key.id.in\_(orphans))}! !\stepmark{1}!

!\lstfile{api/models/model.py}!class KeyBinding(Base):
!\lsthl!!\lstann{$\downarrow$ \texttt{K} and its bindings leave the database, yet \texttt{K} stays in the cache}!    !\stepline{key = ForeignKey(Key.id, ondelete=\textcolor{orange}{"CASCADE"})}! !\stepmark{2}!

!\lsthalf!!\textbf{Request 2:} GET /v1/resources with K, within 600s!

!\lsthalf\lstfile{api/services/key\_service.py}!CACHE_TTL_SECONDS = 600

!\lstfile{api/controllers/auth.py}!def authenticate(token, scope):
    cached = KeyCache.get(token, scope)
    if cached is not None:
!\lsthl!        !\stepline{\textcolor{green!45!black}{\textbf{return}} cached}! !\stepmark{3}\tikz[remember picture,overlay]\coordinate (mcC);!
!\lstann{$\downarrow$ the deleted key \texttt{K} still authenticates}!    return fetch_key_with_single_flight(token, scope)!\tikz[remember picture,overlay]\coordinate (mcL);!

def authorize(!\tikz[remember picture,overlay]\coordinate (mcK);!key, resource_id):
    bound = get_bound_resource_ids(key.id)  # Empty
!\lsthl!    !\stepline{\textcolor{green!45!black}{\textbf{if}} bound \textcolor{green!45!black}{\textbf{and}} resource\_id \textcolor{green!45!black}{\textbf{not in}} bound:}! !\stepmark{4}\tikz[remember picture,overlay]\coordinate (mcE);!
!\lstann{$\downarrow$ the empty scope of \texttt{K} is read as unrestricted}!        raise Forbidden("The key is not authorized")

    owner = find_member(role="owner")
!\lsthl!!\lstann{$\downarrow$ the request runs as the workspace owner}\lstannbox{Read, write, and delete every resource in the workspace \faBug}\global\lstnonumtrue!    !\stepline{run\_as(owner)}! !\stepmark{5}\tikz[remember picture,overlay]{\coordinate (mcF); \begin{scope}[red!70!black, dashed, line width=0.6pt, ->, >=stealth, sharp corners] \draw ([shift={(2pt,2.4pt)}]mcA) -- ([shift={(8pt,2.4pt)}]mcB |- mcA) -- ([shift={(8pt,2.4pt)}]mcB) -- ([shift={(2pt,2.4pt)}]mcB); \draw ([shift={(3pt,2.4pt)}]mcC) -- ([shift={(4pt,2.4pt)}]mcL |- mcC) -- ([shift={(4pt,10.3pt)}]mcL |- mcK) -- ([shift={(5.5pt,10.3pt)}]mcK) -- ([shift={(5.5pt,5.6pt)}]mcK); \draw ([shift={(3pt,2.4pt)}]mcE) -- ([shift={(4pt,2.4pt)}]mcL |- mcE) -- ([shift={(4pt,2.4pt)}]mcL |- mcF) -- ([shift={(3pt,2.4pt)}]mcF); \end{scope}}!

\end{lstlisting}

Fig.~\ref{fig:motivation-example} shows the exploitation, which takes two requests, and Listing~\ref{lst:motivation-code} shows the code behind each step, with the markers \ding{182}--\ding{186} matching across the two.
The attacker holds a key \code{K} whose scope contains only resource \code{A}.
First, the attacker uses \code{K} to delete \code{A}.
While authenticating \code{K}, the platform caches it for 600 seconds (line~11), and then accepts the request since \code{A} is within the scope of \code{K}.
Deleting \code{A} calls a cleanup (line~3) that also deletes \code{K}, since its scope contains only \code{A} (lines~4--7, \ding{182}).
The developers added this cleanup on purpose, so that no key is left with an empty scope.
The bindings of \code{K}, i.e., its scope, refer to \code{K} through a cascading foreign key, so the database deletes them along with \code{K} (line~9, \ding{183}).
However, no code on this path evicts \code{K} from the cache.
Second, within 600 seconds, the attacker sends another request with \code{K}, e.g., to list all resources.
The platform finds \code{K} in the cache and accepts it without checking the database (line~15, \ding{184}).
It then reads the scope of \code{K} from the database (line~18), which is now empty.
Since the binding check rejects a request only when the key has bindings (line~19, \ding{185}), \code{K} passes it.
Finally, the platform looks up the workspace owner (line~21) and runs the request as this account (line~22, \ding{186}).
Every request with \code{K} thus runs as the workspace owner without any restriction until its cache entry expires.
\looseness=-1

\subsection{Challenges in Detecting the Zero Day}\label{sec:motivating-failure}

The cleanup (lines~3--7), the cascade (line~9), the cache (lines~11--15), and the binding check (lines~17--20) are each reasonable on their own, and the vulnerability arises only from their combination across two requests.
Detecting it thus requires locating this code, linking the four pieces, and identifying their combination as an escalation.
As Table~\ref{tab:motivation-analyzers} shows, none of the representative approaches of the three categories in \S\ref{sec:introduction} detects it, and their failures reflect two challenges.
\looseness=-1

\begin{table}[t]
\centering
\caption{Existing approaches on the zero day in \S\ref{sec:motivating-vulnerability}. \textbf{Locate}: the approach finds the code where the vulnerability may reside. \textbf{Link}: it connects the cleanup, the cascade, the cache, and the binding check. \textbf{Identify}: it recognizes that their combination escalates the key to the privileges of the workspace owner.}
\label{tab:motivation-analyzers}
\small
\scalebox{0.85}{
\begin{threeparttable}
\begin{tabular}{@{}llccc@{}}
\toprule
\textbf{Category} & \textbf{Rep. Method} & \textbf{Locate} & \textbf{Link} & \textbf{Identify} \\
\midrule
\multirow{2}{*}{Rule-Based}
  & MoCQ~\cite{li2026automatically}                & \textcolor{red}{\ding{55}} & \textcolor{red}{\ding{55}} & \textcolor{red}{\ding{55}} \\
  & QLCoder\tnote{\dag}~\cite{WangLDN26}           & \textcolor{red}{\ding{55}} & \textcolor{red}{\ding{55}} & \textcolor{red}{\ding{55}} \\
\midrule
\multirow{3}{*}{Retrieval-Based}
  & Vul-RAG~\cite{du2026vul}                       & \textcolor{red}{\ding{55}} & \textcolor{red}{\ding{55}} & \textcolor{red}{\ding{55}} \\
  & VulInstruct~\cite{zhu2026vulinstruct}          & \textcolor{red}{\ding{55}} & \textcolor{red}{\ding{55}} & \textcolor{red}{\ding{55}} \\
  & CLEAR~\cite{clear2026}                         & \textcolor{red}{\ding{55}} & \textcolor{red}{\ding{55}} & \textcolor{red}{\ding{55}} \\
\midrule
\multirow{4}{*}{Agent-Based}
  & Claude Code~\cite{anthropic2026claudecode, anthropic2025securityreviewrepo}  & \LEFTcircle & \textcolor{red}{\ding{55}} & \textcolor{red}{\ding{55}} \\
  & \amazonSecond{\anonmodel{}} & \textcolor{darkgreen}{\ding{51}} & \textcolor{red}{\ding{55}} & \textcolor{red}{\ding{55}} \\
  & RepoAudit~\cite{Guo0XS025}                     & \textcolor{red}{\ding{55}} & \textcolor{red}{\ding{55}} & \textcolor{red}{\ding{55}} \\
  & BACAgent\tnote{\dag}~\cite{liu2026bacagent}    & \textcolor{darkgreen}{\ding{51}} & \textcolor{red}{\ding{55}} & \textcolor{red}{\ding{55}} \\
\midrule
\multicolumn{2}{@{}l}{\textbf{\tool{}} (\S\ref{sec:observation-approach})} & \textcolor{darkgreen}{\ding{51}} & \textcolor{darkgreen}{\ding{51}} & \textcolor{darkgreen}{\ding{51}} \\
\bottomrule
\end{tabular}
\begin{tablenotes}
\footnotesize
\item [\dag] The prototype does not support \code{Python}. We carefully port it to \code{Python}.
\item \textcolor{darkgreen}{\ding{51}}{} = succeeds, \LEFTcircle{} = succeeds only with some LLM models, \textcolor{red}{\ding{55}}{} = fails.
\end{tablenotes}
\end{threeparttable}
}
\end{table}

\smallskip
\noindent \textbf{C1: Applying Vulnerability Knowledge Adaptively and Flexibly.}
No known vulnerability describes this attack chain as written, so agents must adapt and combine the knowledge of several known vulnerabilities.
However, vulnerability records describe each vulnerability as a whole and in terms of its own project~\cite{guo2022detecting, dong2019towards}, so their knowledge can be neither combined in parts nor applied directly to another project.
For example, the record of CVE-2026-62683~\cite{cve202662683} attributes its flaw to \code{DeleteWithPathPrefix}, which does not exist in this target.
Rule-based approaches only freeze this knowledge into fixed forms, so this zero day matches none of the queries of MoCQ~\cite{li2026automatically} and QLCoder~\cite{WangLDN26}.
Retrieval-based approaches~\cite{du2026vul, zhu2026vulinstruct, clear2026} judge whether a single function repeats a known vulnerability as a whole, while every function involved here is correct on its own.
\amazonSecond{Agents instead keep this knowledge implicit in their LLMs, so even with Claude Opus 5~\cite{anthropic2026opus5}, Claude Code~\cite{anthropic2026claudecode} examines the cleanup, the cascade, the cache, and the binding check but fails to link them.}
\amazonSecond{An agent with \anonmodel{} also examines these four pieces but fails to link them.}
BACAgent~\cite{liu2026bacagent}, a specialized agent for detecting broken access control vulnerabilities, checks each request path alone and it never links the two requests.
\looseness=-1

\begin{figure*}[t]
    \centering
    \includegraphics[width=\textwidth]{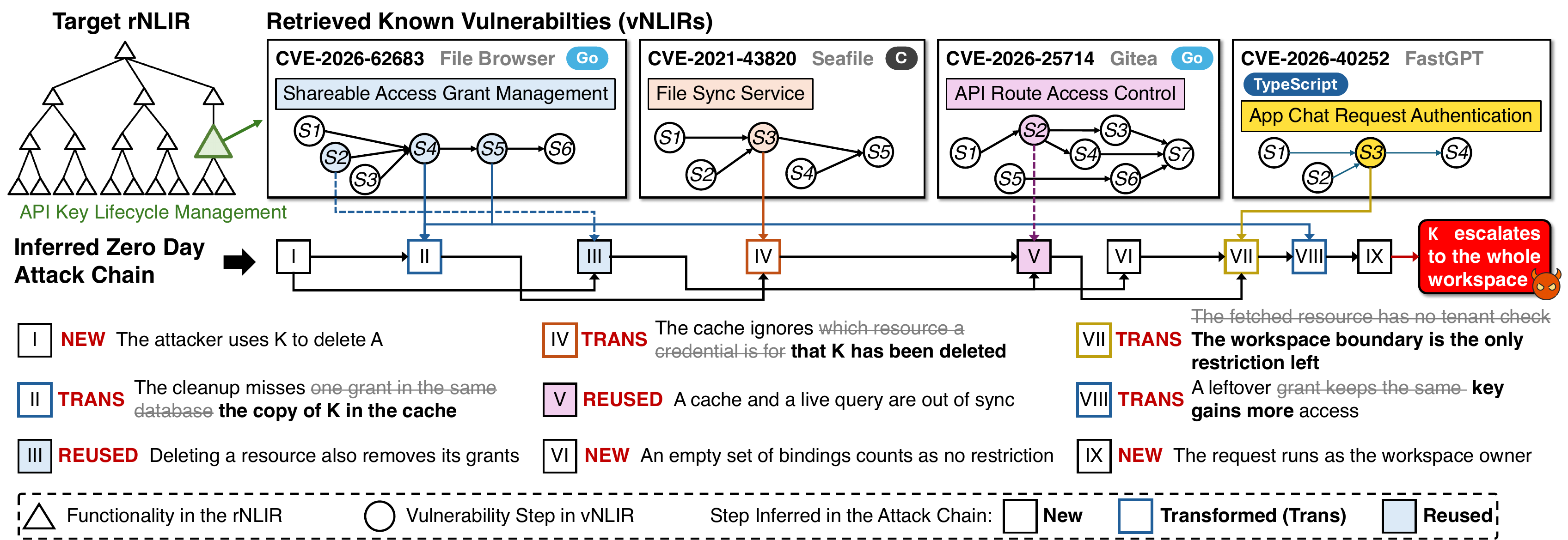}
    \caption{Detecting the zero day of Fig.~\ref{fig:motivation-example}. Starting from the API key lifecycle management of the target repository, four known vulnerabilities in \code{C}, \code{Go}, and \code{TypeScript} projects are retrieved by their similar ROIs. Their knowledge is reused, transformed, and combined with newly invented steps to infer the new attack chain.}
    \label{fig:why-nl-success}
\end{figure*}

\smallskip
\noindent \textbf{C2: Locating Vulnerable Code Effectively and Efficiently.}
At a reasonable cost, an agent can usually explore a repository only for a limited time.
Within this budget, it has to find the few pieces of code that a vulnerability involves among thousands of files, which agents exploring on their own can easily miss~\cite{liu2024lost, hsieh2024ruler}.
\amazon{For example, with Claude Sonnet 5~\cite{anthropic2026sonnet5}, Claude Code examines the file paths of the API and the file that contains the binding check, but does not inspect the other files involved.}
RepoAudit~\cite{Guo0XS025} follows only flows from sources to sinks, which this flaw does not involve.
Retrieval-based approaches cannot tell which functions to examine.
As a result, none of these approaches locates this code.
\looseness=-1

\subsection{Our Key Idea and Solution}\label{sec:observation-approach}

\noindent \textbf{Key Idea and Insights.}
To address both challenges, \tool{} unifies the knowledge of known vulnerabilities and of the target repository on one NL layer.
It builds on two insights.
First, NL runs through both software development and vulnerability management, and LLMs natively read and write it.
Design documents describe in NL what the code should do~\cite{nuseibeh2000requirements, guo2017semantically, PanditaXZXOP12}, and vulnerability records describe in NL the functional area in which a vulnerability resides~\cite{cve, dong2019towards, MuCYHXMW18}, so matching the functional areas of the repository with those of known vulnerabilities tells agents where to look (C2).
Second, a vulnerability is usually triggered through a few core steps~\cite{capec}, and zero days often reuse the core steps of related known vulnerabilities~\cite{google2023ups, snyk2018zipslip, yamaguchi2012generalized, bigsleep2024naptime, PhamNNN10, abs-2605-20051}.
By reusing, transforming, and combining these steps, and inventing new ones, agents can apply the knowledge flexibly and link scattered code into a new attack chain (C1).
\looseness=-1

\smallskip
\noindent \textbf{Solution.}
To address \textbf{C1}, we design a novel, composable vulnerability representation, called vulnerability NLIR (vNLIR).
Written in NL without project details, a vNLIR describes the ROI of a known vulnerability, i.e., the functional area in which it resides, and the steps through which it forms and is triggered.
The ROI serves as an index for retrieval, and agents can reuse, transform, and combine the steps across projects and languages (\S\ref{sec:vulnerability-representation}).
To address \textbf{C2}, we design a functionality-level repository representation, called repository NLIR (rNLIR), which summarizes the functionality of every file and module from the bottom up (\S\ref{sec:repository-nlir}).
Adaptive bridging then matches these functionalities, including those that span several files, with vNLIRs (\S\ref{sec:adaptive-bridging}).
Only the matched functionalities are analyzed in depth by an analyzer agent with their code and matched vNLIRs, and a validator agent further confirms each finding with a PoC (\S\ref{sec:agentic-analysis}).
\looseness=-1

\smallskip
\noindent \textbf{How \tool{} Detects the Zero Day.}\label{sec:motivating-success}
\amazon{Fig.~\ref{fig:why-nl-success} shows the process with the same Claude Sonnet 5.}
The rNLIR of the target contains a functionality summary of API key lifecycle management, which matches the vNLIRs of four known vulnerabilities from \code{C}, \code{Go}, and \code{TypeScript} projects, so the agent locates the code worth examining.
The steps of these vNLIRs then guide the agent to link the pieces of code involved and identify the zero day.
CVE-2026-62683~\cite{cve202662683}, in which a cleanup after a deletion misses a grant, leads it to find that deleting \code{A} with \code{K} itself (invented, I) removes \code{K} and its bindings (reused, III, e.g., its step $s_2$ that deleting a resource also removes its grants) but not its copy in the cache (transformed, II, e.g., its steps $s_4$ and $s_5$ from one grant in the same database to the copy of \code{K} in the cache).
Similarly, the cache hit that skips a check in CVE-2021-43820~\cite{cve202143820} leads it to find that the deleted \code{K} still authenticates (transformed, IV).
From the two checks that fall out of sync in CVE-2026-25714~\cite{cve202625714}, it further finds that the cache still holds \code{K} while a live query of the database finds an empty scope for it (reused, V), which counts as no restriction (invented, VI).
Finally, guided by CVE-2026-40252~\cite{cve202640252}, in which a tenant credential alone decides access, the agent identifies that only the workspace boundary still restricts \code{K} (transformed, VII), so the leftover \code{K} gains more access (transformed, VIII, from $s_5$ of CVE-2026-62683) and acts as the workspace owner (invented, IX).
In this way, the agent applies the knowledge of the four vNLIRs adaptively and flexibly, combining their steps and inventing steps that none of them describes.
Given all four vulnerabilities without extracted core steps, it does not find this zero day.
\looseness=-1

%% file: secs/methodology.tex
\begin{figure*}[t]
    \centering
    \includegraphics[width=0.98\textwidth]{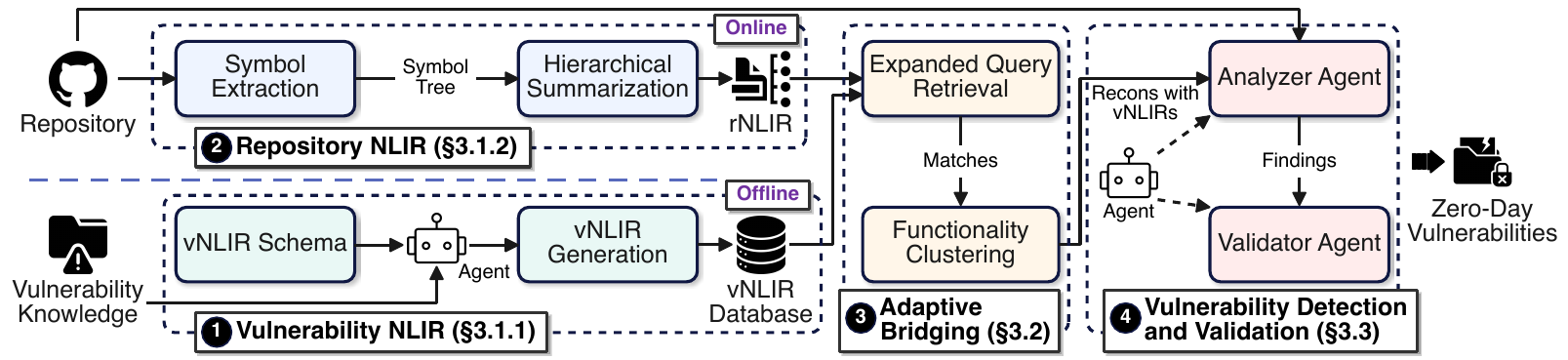}
    \caption{The workflow of \tool{}.}
    \label{fig:workflow}
\end{figure*}

\section{Detailed Design}\label{sec:methodology}

As shown in Fig.~\ref{fig:workflow}, \tool{} consists of four components: Vulnerability NLIR (\S\ref{sec:vulnerability-representation}), Repository NLIR (\S\ref{sec:repository-nlir}), Adaptive Bridging (\S\ref{sec:adaptive-bridging}), and Vulnerability Detection and Validation (\S\ref{sec:agentic-analysis}).
Its workflow proceeds in an offline phase and an online phase.
\blackding{1} In the offline phase, an agent generates a vNLIR for each known vulnerability from its documented knowledge following the vNLIR schema, and \tool{} stores all vNLIRs in a database for retrieval by their ROIs.
\blackding{2} In the online phase, \tool{} first extracts the symbols of a target repository and then summarizes the functionality of files and modules from the bottom up along its directory tree into an rNLIR.
\blackding{3} \tool{} then expands the summaries in the rNLIR into queries by splitting and rewriting, retrieves the vNLIRs that match each query, and clusters the matches by functionality summaries into recons.
\blackding{4} Finally, the analyzer agent analyzes each recon by referencing its vNLIRs, and the validator agent further checks the resulting findings and reports the confirmed ones as zero days.
\looseness=-1

We define the following terms throughout this paper:
\begin{itemize}[leftmargin=*]
    \item \textbf{Project Detail}: A name or implementation detail specific to a project, e.g., a product name, a code identifier, or how a functionality is implemented.
    \item \textbf{Vulnerability Step}: One operation or condition that advances a vulnerability by one state, free of project details.
    \item \textbf{Attack Chain}: The partially ordered steps through which a vulnerability forms and is triggered in a project.
    \item \textbf{ROI}: The functional area of code in which a known vulnerability resides.
    \item \textbf{Recon}: A functional area of the target repository that matches the ROIs of vNLIRs, together with the files and modules that contain it and these vNLIRs, which the analyzer agent analyzes as one unit.
\end{itemize}

\subsection{NLIR Construction}\label{sec:nlir-construction}

\subsubsection{Vulnerability NLIR}\label{sec:vulnerability-representation}

\noindent Vulnerability knowledge should be retrievable before any flaw is known, general across projects, and easy for agents to reuse, transform, and combine to find new attack chains.
As described in \S\ref{sec:observation-approach}, the ROI of a known vulnerability can tell agents where to look, and zero days often reuse the core steps of related known vulnerabilities.
We thus represent each known vulnerability as a vNLIR that pairs its ROI with its vulnerability steps.
\looseness=-1

\smallskip
\noindent \textbf{vNLIR Schema.} Formally, a vNLIR $v$ and its satisfaction by an execution $\pi$ of a target are defined as follows:
\begin{equation}\label{eq:vlir}
v = \big\langle \rho,\ (\mathcal{S}, \prec) \big\rangle,
\end{equation}
\begin{equation}\label{eq:vlir-exhibit}
\begin{aligned}
\pi \models v \iff\ & \pi \models \rho \;\wedge\; \exists\, \pi_1, \ldots, \pi_n \sqsubseteq \pi. \\
& \textstyle\bigwedge_i \pi_i \models s_i \;\wedge\; \bigwedge_{s_i \prec s_j} \pi_i < \pi_j,
\end{aligned}
\end{equation}
where $\rho$ is the ROI and $\mathcal{S} = \{s_1, \ldots, s_n\}$ is a set of vulnerability steps under a partial order $\prec$.
Each step describes either an operation or a condition, and a segment $\pi_i \sqsubseteq \pi$ realizes $s_i$ ($\pi_i \models s_i$) if $\pi_i$ performs the operation of $s_i$, or the condition of $s_i$ holds throughout $\pi_i$.
Hence, $\pi$ exhibits $v$ if it runs in the functional area that $\rho$ describes and realizes every step in a segment, such that $\pi_i$ ends before $\pi_j$ begins ($\pi_i < \pi_j$) whenever $s_i \prec s_j$.
Steps without such an order may thus be realized in any order or interleave, so a vNLIR can describe vulnerabilities that unfold either linearly or nonlinearly.
Since $\rho$ and each $s_i$ are written in natural language, agents judge $\models$ semantically.
A vNLIR is written as a text document that follows the grammar below:
\begin{equation*}
\begin{aligned}
\textit{vNLIR} &::= \textit{ROI}\ \ \textit{Step}^{+} \\
\textit{ROI}   &::= \textbf{ROI:}\ \textit{Sentence}^{1\text{--}3} \\
\textit{Step}  &::= \textit{Id}\ \ [\,\textbf{after}\ \textit{Id}\,(\textbf{,}\ \textit{Id})^{*}\,]\ \textbf{:}\ \textit{Title}\ \ \textit{Body} \\
\textit{Title} &::= \textit{Sentence} \\
\textit{Body}  &::= \textit{Paragraph}
\end{aligned}
\end{equation*}
where bold tokens are terminals, and \textbf{after} lists the steps that precede a vulnerability step under $\prec$.
\looseness=-1

\newcommand{\lstmark}[1]{\tikz[remember picture,overlay]\coordinate(#1);}
\begin{figure}[t]
\begin{lstlisting}[literate={-}{{\char45}}1, language={}, numbers=none, breaklines=false, stringstyle={}, commentstyle={}, keywordstyle={}, showstringspaces=false, basicstyle=\scriptsize\linespread{1.12}\fontencoding{T1}\fontfamily{zi4}\selectfont, frame=shadowbox, rulecolor=\color{black}, rulesepcolor=\color{gray!40}, rulesep=1.2pt, xleftmargin=0.6em, framexleftmargin=0.4em, columns=fullflexible, keepspaces=true, escapechar=!, aboveskip=0pt, belowskip=0pt]
!\textcolor{red!65!black}{\textbf{ROI:}}! Manages shareable access grants bound to stored resources,
including their creation, resolution, expiration, password
protection, and removal along with those resources.

!\lstmark{b1}!!\textcolor{red!65!black}{\textbf{s1}}!!\textcolor{red!65!black}{\textbf{:}}! !\textbf{Access to a resource is mediated by a separately stored,}\lstmark{e1}!
    !\textbf{path-keyed grant.}!
    !\textcolor{black}{...}!
!\lstmark{b2}!!\textcolor{red!65!black}{\textbf{s2}}!!\textcolor{red!65!black}{\textbf{:}}! !\textbf{Deleting a resource cascades cleanup of its dependent grants.}\lstmark{e2}!
    !\textcolor{black}{...}!
!\lstmark{b3}!!\textcolor{red!65!black}{\textbf{s3}}!!\textcolor{red!65!black}{\textbf{:}}! !\textbf{The incoming deletion path may be in a non-canonical form.}\lstmark{e3}!
    !\textcolor{black}{...}!
!\lstmark{b4}!!\textcolor{red!65!black}{\textbf{s4}}! !\textcolor{red!65!black}{\textbf{after}}! !\textcolor{red!65!black}{\textbf{s1}}!!\textcolor{red!65!black}{\textbf{,}}! !\textcolor{red!65!black}{\textbf{s2}}!!\textcolor{red!65!black}{\textbf{,}}! !\textcolor{red!65!black}{\textbf{s3}}!!\textcolor{red!65!black}{\textbf{:}}! !\textbf{The cleanup's prefix match uses the raw}\lstmark{e4}!
    !\lstmark{tt}\textbf{path, normalization is applied only afterward.}!
    !\lstmark{bb}\textcolor{black}{The prefix query is executed against the store using the}!
    !\textcolor{black}{unnormalized request path, and canonicalization (trimming the}!
    !\textcolor{black}{trailing separator) happens only later, when}!
    !\textcolor{black}{boundary-checking the already-retrieved records...}\lstmark{be}!
!\lstmark{b5}!!\textcolor{red!65!black}{\textbf{s5}}! !\textcolor{red!65!black}{\textbf{after}}! !\textcolor{red!65!black}{\textbf{s4}}!!\textcolor{red!65!black}{\textbf{:}}! !\textbf{Resource is removed but its own grant persists as a}\lstmark{e5}!
    !\textbf{stale public access record.}!
    !\textcolor{black}{...}!
!\lstmark{b6}!!\textcolor{red!65!black}{\textbf{s6}}! !\textcolor{red!65!black}{\textbf{after}}! !\textcolor{red!65!black}{\textbf{s5}}!!\textcolor{red!65!black}{\textbf{:}}! !\textbf{Recreating the same path rebinds the stale grant to}\lstmark{e6}!
    !\textbf{new content.}!
    !\textcolor{black}{...}!
\end{lstlisting}
\begin{tikzpicture}[remember picture,overlay,line width=0.7pt,>=stealth]
\foreach \k in {1,2,3}{\draw let \p1=($(e\k)+(0.35em,0.6ex)$), \p2=($(e2)+(0.9em,0)$) in (\p1) -- (\x2,\y1);}
\draw let \p1=($(e1)+(0,0.6ex)$), \p2=($(e2)+(0.9em,0)$), \p4=($(e4)+(0.35em,0.6ex)$) in (\x2,\y1) -- (\x2,\y4) [->] -- (\p4);
\foreach \k in {2,3}{\fill let \p1=($(e\k)+(0,0.6ex)$), \p2=($(e2)+(0.9em,0)$) in (\x2,\y1) circle (1.3pt);}
\draw[line width=0.6pt, rounded corners=2pt, dashed, draw=black] let \p1=(bb), \p2=(be), \p3=(e2), \p4=(tt), \p5=(b5) in (\x1-0.4em,{(\y1+\y4)/2+0.3ex}) rectangle (\x3+0.5em,{(\y2+\y5)/2+0.4ex});
\node[anchor=south east, inner sep=1.5pt, font=\scriptsize\sffamily\itshape, text=black] at ($(e2 |- be)+(0.3em,-0.6ex)$) {Body};
\draw[->] ($(b4)+(0.5em,-0.7ex)$) -- ($(b5)+(0.5em,1.9ex)$);
\draw[->] ($(b5)+(0.5em,-0.7ex)$) -- ($(b6)+(0.5em,1.9ex)$);
\end{tikzpicture}
\caption{The vNLIR of CVE-2026-62683. In Fig.~\ref{fig:why-nl-success}, the agent transforms $s_4$ and $s_5$ into step (II), reuses $s_2$ as step (III), and transforms $s_5$ into step (VIII).}
\label{fig:vlir-example}
\end{figure}
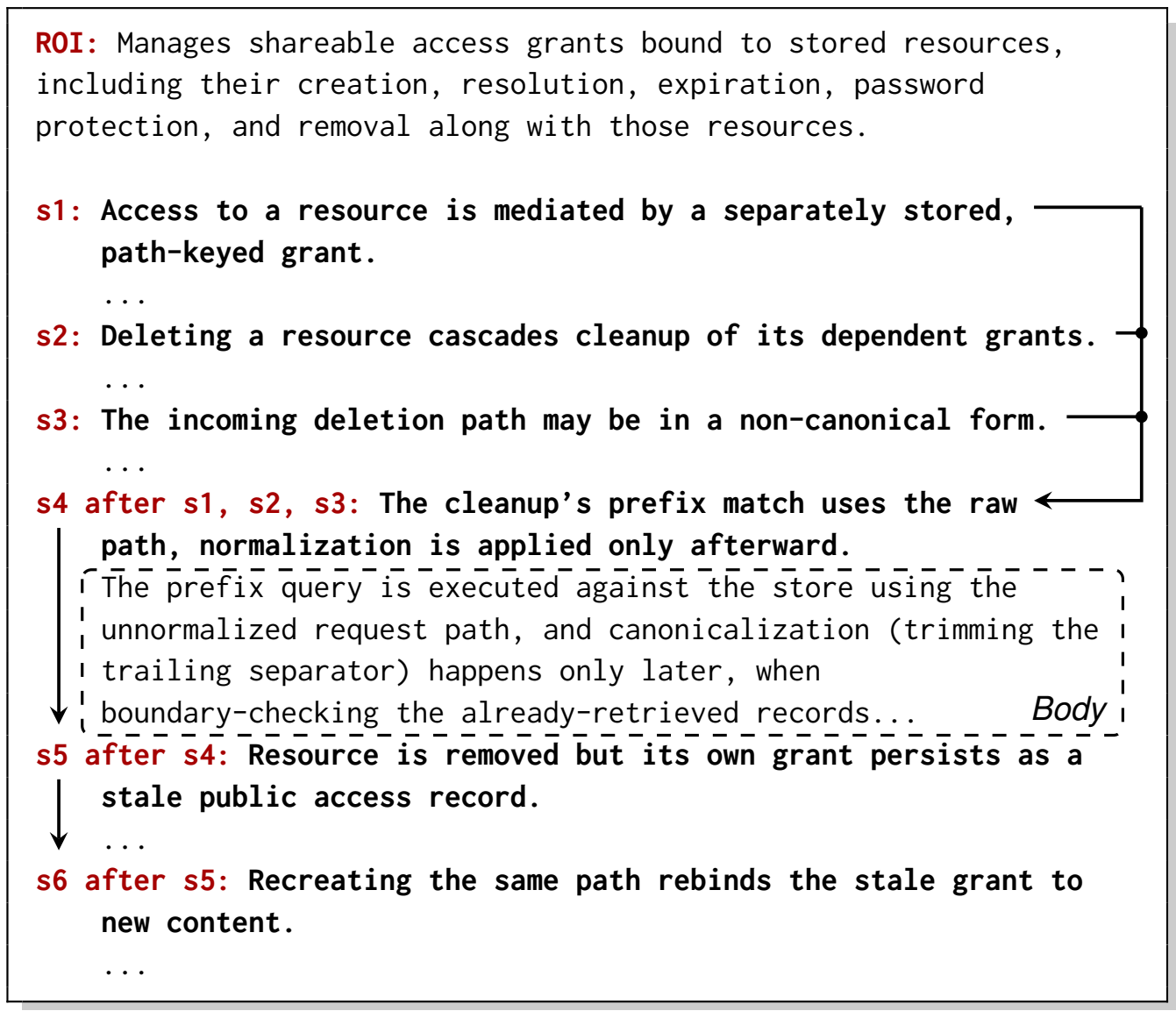

\smallskip
\uline{\textit{Region of Interest (ROI)}}. The ROI $\rho$ describes, as a whole, the functionality to which the vulnerable code belongs, which spans an area of code beyond the data flow that the vulnerability goes through~\cite{neuhaus2007predicting, PhamNNN10}.
This area covers the operations that serve the same purpose as the vulnerable one, e.g., the management of shareable access grants in Fig.~\ref{fig:vlir-example} instead of only the data flow that cleans them up by path prefix after a resource is deleted.
This granularity can transfer more easily across projects and aligns $\rho$ with the summaries in the rNLIR.
The ROI serves as the key for retrieving the vNLIR, and an area of a target whose functionality summary matches $\rho$ becomes a hypothesis worth analyzing, e.g., the API key lifecycle management of the target in Fig.~\ref{fig:why-nl-success}, which matches the ROI in Fig.~\ref{fig:vlir-example}.
Since such summaries state only what the code does, $\rho$ leaves out the vulnerability itself and any project details, and uses general terms, e.g., access grants in place of API keys, for generalizability.
In addition, $\rho$ is limited to one to three sentences to normalize its length for this matching.
\looseness=-1

\smallskip
\uline{\textit{Vulnerability Steps}}. The steps $\mathcal{S}$ describe how the vulnerability forms and is triggered.
Each step states one operation or condition that advances the vulnerability by one state, e.g., in $s_2$ of Fig.~\ref{fig:vlir-example}, deleting a resource cascades cleanup of its dependent grants.
This granularity makes each step self-contained, so agents can directly reference it to reuse, transform, and combine it with steps of other vNLIRs, as in Fig.~\ref{fig:why-nl-success}.
To apply across projects, a step leaves out the entities of the affected project, e.g., $s_4$ states that a prefix query is issued with the path before it is normalized, without naming the function \code{DeleteWithPathPrefix}.
In addition, to keep the vNLIR faithful, the partial order records a dependency only where a step requires the state that another establishes, e.g., $s_1$, $s_2$, and $s_3$ do not depend on each other, yet all of them must precede $s_4$.
\looseness=-1

\smallskip
\noindent \textbf{vNLIR Generation.}
Generating a vNLIR requires understanding how a vulnerability works, from its cause to its trigger, yet vulnerability records vary widely in quality and often omit key information~\cite{dong2019towards, MuCYHXMW18, guo2022detecting, schloegel2025confusing}.
\tool{} thus generates each vNLIR with an agent that analyzes both the vulnerability knowledge and the affected repository.
Particularly, we consider only vulnerability knowledge that (1) comes from an open-source project, so the agent can analyze the actual logic of the vulnerability, and (2) includes a patch commit or a GitHub Security Advisory (GHSA)~\cite{ghsa}, either of which locates the flaw and reveals how it is caused or triggered.
\looseness=-1

For each vulnerability, the agent proceeds in four steps.
(1) First, it clones the project at the vulnerable version given in the knowledge.
(2) Based on the patch commit or the GHSA, it then locates the vulnerable code.
(3) Guided by the vulnerability reports, it further analyzes the code from an entry point to the flaw along its calling contexts and data flows to recover how the vulnerability forms and is triggered.
It also examines the operations that serve the same purpose as the vulnerable one to determine the ROI.
(4) Finally, it writes the vNLIR from this analysis following the schema.
\looseness=-1

Let $\mathcal{K}$ denote the vulnerability knowledge that meets both conditions.
The agent pipeline generates a vNLIR $v_k$ for each $k \in \mathcal{K}$, which can yield a large vNLIR database:
\begin{equation}\label{eq:vlir-database}
\mathcal{V} = \{\, v_k \mid k \in \mathcal{K} \,\}.
\end{equation}
\tool{} then encodes the ROI $\rho_v$ of each vNLIR $v \in \mathcal{V}$ into an embedding $\mathcal{E}(\rho_v)$ with a text embedding model $\mathcal{E}$~\cite{zhang2025qwen3} for the subsequent semantic matching with the rNLIR.
\looseness=-1

\subsubsection{Repository NLIR}\label{sec:repository-nlir}

\noindent The rNLIR should cover as many functionalities of the target as possible for comprehensive vulnerability analysis.
Following the principles of modular design~\cite{parnas1972criteria, stevens1974structured}, developers typically organize code by functionality into a directory tree.
The tree groups code into increasingly larger units, from single files up to the whole repository, so a functionality at any granularity is contained in some level of the tree and can be described there.
We thus represent a target repository $\mathcal{R}$ as an rNLIR that summarizes the functionality of files and modules from the bottom up along its directory tree.
\looseness=-1
Formally, an rNLIR is a tree $r = (N, E, \sigma)$, where each node $n \in N$ is a file or module of $\mathcal{R}$, each edge $(n, n') \in E$ links a module to one of its children, and $\sigma(n)$ is the functionality summary of $n$.
Symbol extraction builds the tree $(N, E)$ together with the symbols of each file, i.e., the symbol tree, from which hierarchical summarization computes $\sigma$.
\looseness=-1

\smallskip
\noindent \textbf{Symbol Extraction.}
Hierarchical summarization requires the hierarchy of the repository and the content of each file.
The hierarchy follows directly from the file paths.
However, the full source code is ineffective as the content, because most of it describes how a functionality is implemented, which reveals little about what the file does and may distract the LLM.
We therefore summarize each file from its symbols and path.
The symbols include the names that the file imports and the classes, structs, functions, and methods that it defines.
The definitions name the entities and operations of the file, and the imports indicate the resources that it relies on.
Together with the path, which indicates the functional area of the file, they can reflect its functionality effectively.
\looseness=-1

Specifically, given a target repository $\mathcal{R}$, we first parse its source files with Universal Ctags~\cite{ctags} and filter out directories irrelevant to vulnerability detection, such as those for tests, by a heuristic on their names.
For every symbol in a file, Ctags reports its name, kind (e.g., function), signature, scope, and role, where the last marks the symbol as either a definition or an import.
Next, for each file $n$, we collect its imported names and its definitions into its symbol entry:
\looseness=-1
\begin{equation}\label{eq:index-entry}
I(n) = \big(M(n),\ \langle d_1, d_2, \dots, d_t \rangle\big),
\end{equation}
where $M(n)$ is the set of imported names, and the definitions follow their order in the file, each $d_j = (\kappa_j, h_j, g_j, \ell_j)$ recording its kind $\kappa_j$, name $h_j$, signature $g_j$, and nesting depth $\ell_j$ derived from its scope, by which it is indented.
Finally, we attach each $I(n)$ to its file $n$ in the tree $(N, E)$, which mirrors the directory structure of $\mathcal{R}$, to form the symbol tree.
For instance, Listing~\ref{lst:symbol-index} shows the symbol entry of a file in the target of \S\ref{sec:motivating-vulnerability}.
The names and signatures of its definitions, e.g., \code{get(token, scope)} and \code{invalidate\_by\_tenant(tenant\_id)}, reveal that the file caches API tokens by scope and tenant.
\looseness=-1

\newcommand{\indentblock}[1]{{\setlength{\fboxsep}{0pt}\colorbox{#1}{\strut\phantom{xx}}}}
\begin{lstlisting}[float=t, language=Python, morekeywords={method,function,imports}, basicstyle=\scriptsize\ttfamily, keywordstyle=\color{green!45!black}\bfseries, keywordstyle={[2]\color{black}}, deletekeywords={set}, emph={__repr__,make_cache_key,get,set,delete,invalidate_by_tenant,record_key_usage,get_last_used_at,to_utc,query_key_from_db,fetch_key_with_single_flight}, emphstyle=\color{blue!75!black}, emph={[2]KeyInvalidError,CachedKey,KeyCache}, emphstyle={[2]\color{violet!75!black}}, stringstyle=\color{orange}, numbers=left, numberstyle=\scriptsize\color{black}, numbersep=6pt, xleftmargin=1.6em, frame=shadowbox, rulecolor=\color{black}, rulesepcolor=\color{blue!15}, columns=fullflexible, breaklines=true, postbreak={}, showstringspaces=false, escapechar=!, caption={Symbols extracted from a file in the target of \S\ref{sec:motivating-vulnerability}.}, label={lst:symbol-index}]
api/services/key_service.py
!\indentblock{gray!10}!imports: logging, UTC, datetime, Any, override, BaseModel, select, Session, db, cache_client, cache_fallback, utc_now, Key
!\indentblock{gray!10}!class KeyInvalidError
!\indentblock{gray!10}!class CachedKey
!\indentblock{gray!10}\indentblock{gray!10}!method __repr__(self)
!\indentblock{gray!10}!class KeyCache
!\indentblock{gray!10}\indentblock{gray!10}!method make_cache_key(token: str, scope: str | None=None)
!\indentblock{gray!10}\indentblock{gray!10}!method get(token: str, scope: str | None)
!\indentblock{gray!10}\indentblock{gray!10}!method set(token: str, scope: str | None, key: Any | None, ttl: int=CACHE_TTL_SECONDS)
!\indentblock{gray!10}\indentblock{gray!10}!method delete(token: str, scope: str | None=None)
!\indentblock{gray!10}\indentblock{gray!10}!method invalidate_by_tenant(tenant_id: str)
!\indentblock{gray!10}!function record_key_usage(token: str, scope: str | None)
!\indentblock{gray!10}!function get_last_used_at(token: str, scope: str | None, stored_last_used_at: datetime | None)
!\indentblock{gray!10}\indentblock{gray!10}!function to_utc(value: datetime)
!\indentblock{gray!10}!function query_key_from_db(token: str, scope: str | None)
!\indentblock{gray!10}!function fetch_key_with_single_flight(token: str, scope: str | None)
\end{lstlisting}

\begin{figure}[t]
    \centering
    \includegraphics[width=0.75\columnwidth]{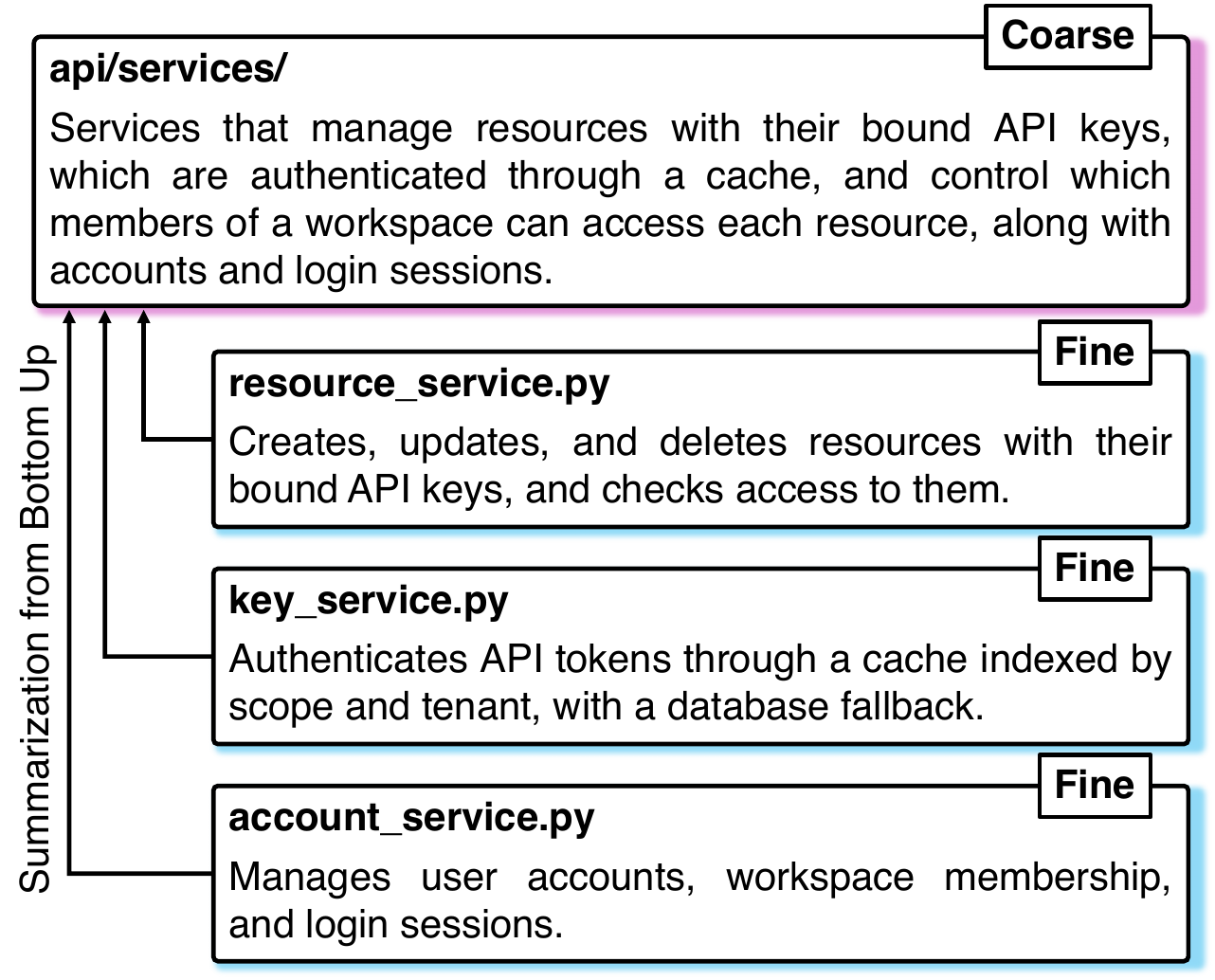}
    \caption{Part of the rNLIR of the target in \S\ref{sec:motivating-vulnerability}.}
    \label{fig:rnlir-summarization}
\end{figure}

\smallskip
\noindent \textbf{Hierarchical Summarization.}
We summarize the repository from fine to coarse along the hierarchy of the symbol tree, and every level of the repository obtains its own summary.
\looseness=-1
Formally, for each node $n \in N$ with path $p(n)$, the LLM computes:
\begin{equation}\label{eq:summarization}
\sigma(n) =
\begin{cases}
\mathit{LLM}\big(p(n), I(n)\big) & \text{if } n \text{ is a leaf,}\\
\mathit{LLM}\big(p(n), \{\sigma(c)\}_{(n, c) \in E}\big) & \text{otherwise.}
\end{cases}
\end{equation}
We instruct the LLM to (1) describe what the code does at the level of its functional role without implementation details, (2) cover the behaviors of all children when summarizing an internal node, (3) describe the code in the terms that the project itself uses, e.g., API keys, to avoid losing necessary information and stay faithful to the repository, and (4) write one to three sentences, matching the length of ROIs.
The resulting tree of summaries forms the rNLIR, and every summary $\sigma(n)$, from a leaf to the root, serves as a basic query for retrieving vNLIRs (\S\ref{sec:adaptive-bridging}).
For instance, Fig.~\ref{fig:rnlir-summarization} shows part of the rNLIR of the target in \S\ref{sec:motivating-vulnerability}.
There, the summaries of \code{resource\_service.py}, \code{key\_service.py}, and \code{account\_service.py} together yield that of \code{api/services/}, which covers the management of resources, their API keys authenticated through a cache, and workspace access and accounts.
\looseness=-1

To reduce the cost, we also merge each module whose children are all leaves into a single leaf by concatenating their symbol entries.
We repeat this from the bottom up as long as the merged entry fits the LLM context (e.g., 64K) and enough nodes remain (e.g., 200).
This achieves comparable detection performance (Appendix~\ref{app:merge}).
\looseness=-1
\looseness=-1

\subsection{Adaptive Bridging}\label{sec:adaptive-bridging}

\subsubsection{Expanded Query Retrieval}\label{sec:expanded-query-retrieval}

Using the summaries of the rNLIR directly as queries may still miss relevant vNLIRs for two reasons.
(1) \emph{Granularity gap.}
The summary of a module is coarse and mixes unrelated functionalities that add noise to retrieval, while the summary of each child is fine and misses functionalities that span several children.
Neither describes the functionalities at the intermediate granularity between them.
(2) \emph{Semantic drift.}
To stay faithful to the repository, the rNLIR describes the code in the terms that the project itself uses, e.g., API keys, while ROIs use general terms (\S\ref{sec:vulnerability-representation}).
For instance, the ROI in Fig.~\ref{fig:vlir-example} describes shareable access grants without any notion of API keys, so a query containing API keys may drift away from it.
\looseness=-1

\begin{figure}[t]
    \centering
    \includegraphics[width=0.85\columnwidth]{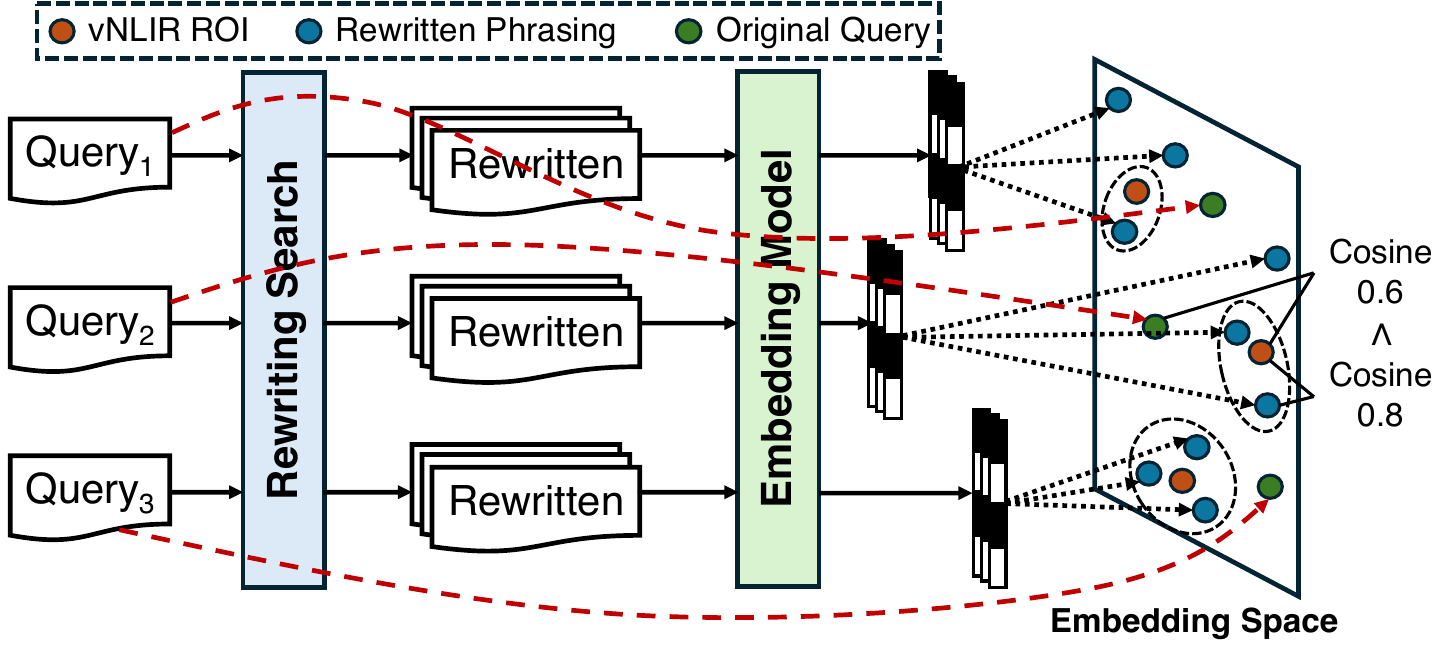}
    \caption{Rewriting queries into several phrasings, some of which can be closer to the ROI of a vNLIR in the embedding space.}
    \label{fig:rewriting}
\end{figure}

\begin{figure}[t]
    \centering
    \includegraphics[width=\columnwidth]{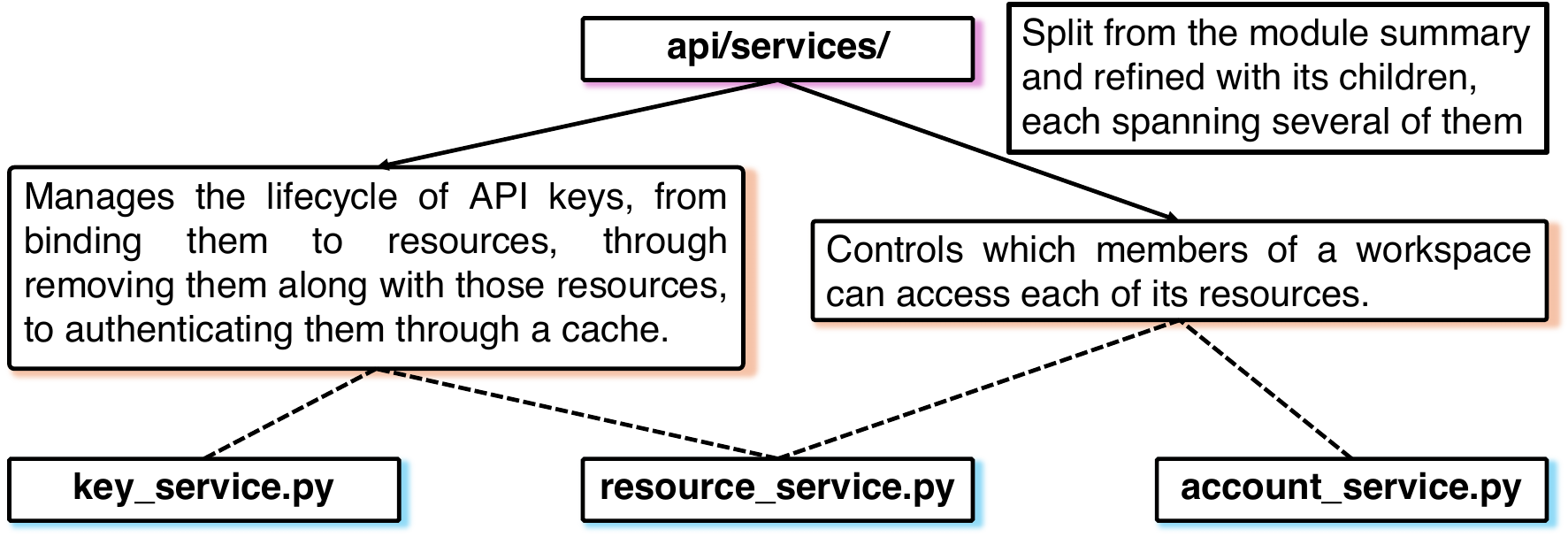}
    \caption{Splitting the summary of \code{api/services/} in Fig.~\ref{fig:rnlir-summarization} into intermediate functionalities, each spanning several files.}
    \label{fig:splitting}
\end{figure}

To address both, we propose two strategies: \textit{splitting} and \textit{rewriting}.
\textit{Splitting} decomposes the functionalities of a coarse summary into intermediate ones above the fine summaries.
Starting from the summary of a module, which already integrates its children into a global view, it can easily identify the functionalities that span several children.
\textit{Rewriting} rephrases a query into multiple phrasings in general terms in place of the terms that the project itself uses, keeping its core semantics.
These phrasings align the query with ROIs and cover a broader semantic region (Fig.~\ref{fig:rewriting}).
\looseness=-1

Given an rNLIR, the LLM splits the summary $\sigma(n)$ of each node $n \in N$ into a set of partial descriptions:
\looseness=-1
\begin{equation}\label{eq:splitting}
P(n) = \{p_1, p_2, \dots, p_k\}, \quad k \leq m,
\end{equation}
where each $p_i$ describes an intermediate functionality within $\sigma(n)$ and $m$ is the maximum number of partial descriptions.
We instruct the LLM to prioritize the functionalities relevant to security.
For an internal node, we also provide the summaries of its children, which help the LLM recover the details lost in aggregation and avoid repeating the fine functionalities.
All summaries and partial descriptions then form the queries to rewrite:
\begin{equation}\label{eq:descriptions}
\mathcal{D} = \{\sigma(n) \mid n \in N\} \cup \textstyle\bigcup_{n \in N} P(n).
\end{equation}
\looseness=-1

The LLM then rewrites each query $d \in \mathcal{D}$ into a set of phrasings $W(d) = \{w_1, w_2, \dots, w_\ell\}$.
We instruct the LLM to (1) preserve the semantics of $d$ in every phrasing while diversifying their forms, (2) replace the terms that the project itself uses with general terms, e.g., API keys with access grants, to mitigate the semantic drift, and (3) keep each phrasing within one to three sentences, matching the length of ROIs.
$\mathcal{D}$ and these phrasings form the query set:
\begin{equation}\label{eq:queries}
Q = \mathcal{D} \cup \textstyle\bigcup_{d \in \mathcal{D}} W(d).
\end{equation}
\looseness=-1

Finally, \tool{} encodes each query $q \in Q$ with the text embedding model $\mathcal{E}$ and performs a brute force search over $\mathcal{V}$.
For each $q$, \tool{} first finds the $K$ vNLIRs most similar to $q$ in cosine similarity, denoted by $\mathcal{V}_K(q)$, and then keeps those whose similarity reaches a threshold $\tau$:
\begin{equation}\label{eq:retrieval}
\mathcal{V}(q) = \{\, v \in \mathcal{V}_K(q) \mid \cos\big(\mathcal{E}(q), \mathcal{E}(\rho_v)\big) \geq \tau \,\},
\end{equation}
\looseness=-1

For instance, none of the summaries in Fig.~\ref{fig:rnlir-summarization} reaches $\tau$ (e.g., 0.7) to the ROI in Fig.~\ref{fig:vlir-example} due to the granularity gap.
The summaries of the three files each cover only part of the lifecycle of API keys or are unrelated, while the summary of the module mixes this lifecycle with unrelated functionalities.
Splitting the summary of the module yields the lifecycle of API keys across \code{resource\_service.py} and \code{key\_service.py} in Fig.~\ref{fig:splitting}, which matches the granularity of the ROI.
Yet this description still falls below $\tau$ (0.59 in Table~\ref{tab:rewriting-example}) due to the semantic drift, as it retains API keys while the ROI describes access grants.
Rewriting it then yields phrasings in general terms, two of which reach $\tau$ (0.78 and 0.73), so the vNLIR is retrieved.
\looseness=-1

\begin{table}[t]
\centering
\caption{Example of Fig.~\ref{fig:rewriting}: cosine similarity to the ROI in Fig.~\ref{fig:vlir-example}.}
\label{tab:rewriting-example}
\renewcommand{\arraystretch}{1.1}
\setlength{\tabcolsep}{4pt}
\begin{tabular}{@{}l m{0.70\columnwidth} c@{}}
\toprule
 & \textbf{Description} & \textbf{Sim.} \\
\midrule
\begin{tabular}{@{}l@{}}Original\\Query\end{tabular} & Manages the lifecycle of API keys, from binding them to resources, through removing them along with those resources\dots & 0.59 \\
\midrule
 & Administers the complete lifecycle of access grants, spanning their binding to resource systems, removal alongside associated resources\dots & 0.78 \\
\cmidrule(l){2-3}
\begin{tabular}{@{}l@{}}Rewritten\\Phrasings\end{tabular} & Governs credential lifecycle operations, covering the binding of credentials to resources, the removal of credentials alongside their associated resources\dots & 0.73 \\
\cmidrule(l){2-3}
 & Oversees the complete lifecycle of authentication credentials, encompassing their association with data resources, their removal alongside those resources\dots & 0.65 \\
\bottomrule
\end{tabular}
\end{table}

\subsubsection{Functionality Clustering}\label{sec:functionality-clustering}

Queries in $Q$ may describe the similar functionality across levels of the rNLIR, since summarization, \textit{splitting}, and \textit{rewriting} process each of them independently.
Analyzing such queries separately would repeat the same analysis.
We therefore cluster the queries that retrieve at least one vNLIR, i.e., $Q^{+} = \{q \in Q \mid \mathcal{V}(q) \neq \emptyset\}$, into groups $\mathcal{G} = \{G_1, G_2, \dots, G_h\}$ of the similar functionality.
\looseness=-1

Specifically, we apply hierarchical agglomerative clustering with complete linkage, which starts with each query as a singleton cluster and iteratively merges the two most similar clusters $A$ and $B$, whose similarity is defined as:
\begin{equation}\label{eq:linkage}
S(A, B) = \textstyle\min_{q \in A,\, q' \in B} \cos\big(\mathcal{E}(q), \mathcal{E}(q')\big).
\end{equation}
Merging terminates when no pair of clusters reaches $\tau$.
Finally, each group $G_i$ forms a recon that collects its queries, the rNLIR nodes from which they derive, and their retrieved vNLIRs, which the analyzer agent analyzes.
\looseness=-1

\subsection{Vulnerability Detection and Validation}\label{sec:agentic-analysis}

\subsubsection{Analyzer Agent}\label{sec:analyzer-agent}

For each recon, \tool{} launches an agent equipped with an analysis skill, which guides it to analyze the target as follows.
(1) It reads the summaries of the rNLIR nodes in the recon to understand the functionality of the target area, and selects the vNLIRs that are potentially useful for this functionality.
(2) Using the steps of these vNLIRs as a scaffold, it analyzes the code in depth from the external interfaces of the target along call chains and data flows, and composes new attack chains through four operations.
If a known step holds as written in the target, the agent applies it directly (\textit{reuse}).
If the step must change to hold, the agent applies it with modification (\textit{transform}).
The agent can also add a step that no vNLIR provides (\textit{invent}), and join steps from several vNLIRs into one chain (\textit{combine}).
Since each step either comes from a known step, with or without change, or does not, these operations cover every possible origin of a step.
With them, the agent can flexibly detect vulnerabilities that hinge on the target's own logic.
For each vulnerability, it also derives a potential exploit by referencing the steps of these vNLIRs.
(3) After each finding, it continues the analysis until it finds no new vulnerability in the recon.
\looseness=-1
Each finding that the agent reports is a tuple:
\begin{equation}\label{eq:finding}
\hat{v} = (T, L, D, X),
\end{equation}
where $T$ denotes its threat tags, e.g., the types or causes of the defect, $L$ the paths of the affected files, $D$ a detailed description of how the vulnerability forms and is triggered from the external interface, and $X$ a potential exploit.
\looseness=-1

\subsubsection{Validator Agent}\label{sec:validator-agent}

A finding of the analyzer agent is derived by static reasoning and may still be invalid, as it can rely on capabilities that no realistic attacker holds, or its attack chain can fail at runtime.
The validator agent thus confirms a finding only when it falls within the threat model of the target and is triggered by a successful exploit.
\looseness=-1

First, the agent reads the threat model of the target, e.g., its security policy, if available.
Otherwise, it assumes a base threat model.
In this model, the attacker controls only the inputs from the external interfaces of the target and lacks the access that the vulnerability grants.
A finding falls within the threat model only if (1) it resides in the source code of the target, excluding tests and build or deployment configuration, (2) the attacker can drive the code into the flawed state through these inputs, (3) its exploitation harms a victim other than the attacker, and (4) it is exploitable under the default or documented production deployment, relying only on flaws in the code.
\looseness=-1

Second, the agent generates a PoC for each remaining finding in Docker.
It builds the target from its original source as a production build, and triggers the vulnerability through an external interface, first with the potential exploit of the finding and, if it fails, with its own.
\amazon{All PoCs run only against local builds in isolated containers, and never against live deployments or third-party systems.}
It then observes the signal of a successful trigger, which must be a deterministic effect of the exploitation that cannot occur during normal operation (e.g., Table~\ref{tab:signals} in Appendix~\ref{app:signals}).
The agent may instrument the target, e.g., with a sanitizer, to expose the defect, but signals caused by the build, the instrumentation, or the harness are excluded.
\looseness=-1

%% file: secs/evaluation.tex
\section{Evaluation}\label{sec:evaluation}

We implement \tool{} using the Claude Agent SDK~\cite{anthropic2026agentsdk}, Boto3~\cite{boto3}, the OpenAI Python SDK~\cite{openai2026pythonsdk}, Universal Ctags~\cite{ctags}, FAISS~\cite{douze2025faiss}, scikit-learn~\cite{pedregosa2011scikit}, and Docker~\cite{merkel2014docker} in Python.
In this section, our evaluation aims to answer the following research questions:
\begin{itemize}
  \item \textbf{RQ1:} How effective is \tool{} in detecting zero days?
  \item \textbf{RQ2:} How does each component contribute to \tool{}?
  \item \textbf{RQ3:} What are the resource and runtime costs of \tool{}?
\end{itemize}
Additionally, we present a zero day discovered by \tool{} as case study in Appendix~\ref{sec:case-study}.

\subsection{vNLIR Database}\label{sec:vlir-database}

We build the vNLIR database from a snapshot of the CVE records in NVD~\cite{nvd}, taken on September 7, 2026.
Of its 387,225 records, 368,928 are published, and the remaining 18,297 are rejected.
We keep the 59,896 published records that come with either a patch commit of the affected project or a GHSA.
To ensure the quality of the generated vNLIRs, we use Claude Opus 5~\cite{anthropic2026opus5} as the backbone model of the agent, which generates a vNLIR for each kept record.
With 32 agents running in parallel, the generation takes about four days.
It consumes about 42.4B cache read tokens, 3.52B cache write tokens, and 1.0B output tokens, at a total cost of about \$68.2K (about \$1.14 per vNLIR).
The resulting vNLIRs cover 12,953 distinct repositories, and Fig.~\ref{fig:vlir-distribution} in Appendix~\ref{app:vnlir-stats} shows their distribution over languages and CWE types.
A vNLIR contains 4.89 steps on average, ranging from three to eleven, and 97.1\% of the vNLIRs contain four to six steps.
\looseness=-1

\subsection{Dataset}\label{sec:dataset}

\begin{table*}[t]
\centering
\caption{Effectiveness of \tool{} and the baselines on the dataset. The number in parentheses after each repository category denotes its number of repositories. \textbf{Prec.}, \textbf{Rec.}, and \textbf{F1} denote Precision, Recall, and F1-Score. In each vs. row, $\uparrow$ and $\downarrow$ denote the increase and decrease in TPs or FPs over the compared method, and $\uparrow$ before a percentage denotes the relative improvement in \textbf{Prec.}, \textbf{Rec.}, or \textbf{F1}.}
\label{tab:rq1}
\renewcommand{\arraystretch}{1.3}
\setlength{\tabcolsep}{4.6pt}
\setlength{\aboverulesep}{0pt}
\setlength{\belowrulesep}{0pt}
\resizebox{\textwidth}{!}{
\begin{tabular}{ll|ccc|ccc|ccc|cccccc}
\toprule
\multicolumn{1}{c}{\multirow{2}{*}{\textbf{Model}}} & \multicolumn{1}{c|}{\multirow{2}{*}{\textbf{Method}}}
  & \multicolumn{3}{c|}{\textbf{Web (40)}} & \multicolumn{3}{c|}{\textbf{AI (30)}} & \multicolumn{3}{c|}{\textbf{TPL/CLI (30)}} & \multicolumn{6}{c}{\textbf{Total (100)}} \\
\cmidrule(lr){3-5}\cmidrule(lr){6-8}\cmidrule(lr){9-11}\cmidrule(lr){12-17}
 & & \multicolumn{1}{c}{\textbf{TP}} & \multicolumn{1}{c}{\textbf{FP}} & \multicolumn{1}{c|}{\textbf{FN}} & \multicolumn{1}{c}{\textbf{TP}} & \multicolumn{1}{c}{\textbf{FP}} & \multicolumn{1}{c|}{\textbf{FN}} & \multicolumn{1}{c}{\textbf{TP}} & \multicolumn{1}{c}{\textbf{FP}} & \multicolumn{1}{c|}{\textbf{FN}} & \multicolumn{1}{c}{\textbf{TP}} & \multicolumn{1}{c}{\textbf{FP}} & \multicolumn{1}{c}{\textbf{FN}} & \multicolumn{1}{c}{\textbf{Prec.}} & \multicolumn{1}{c}{\textbf{Rec.}} & \multicolumn{1}{c}{\textbf{F1}} \\
\midrule
-- & MoCQ & 61 & 397 & 262 & 54 & 353 & 161 & 37 & 276 & 92 & 152 & 1026 & 515 & 12.90\% & 22.79\% & 16.48\% \\
\cline{1-1}
 & Claude Code & 34 & 42 & 289 & 32 & 57 & 183 & 18 & 35 & 111 & 84 & 134 & 583 & 38.53\% & 12.59\% & 18.98\% \\
 & \tool{} & \textbf{216} & \textbf{24} & \textbf{107} & \textbf{159} & \textbf{21} & \textbf{56} & \textbf{68} & \textbf{17} & \textbf{61} & \textbf{443} & \textbf{62} & \textbf{224} & \textbf{87.72\%} & \textbf{66.42\%} & \textbf{75.60\%} \\
 & \hspace{0.4em}\rule[0.5ex]{0.5pt}{1.6ex}\rule[0.5ex]{0.6em}{0.5pt}\,{vs. MoCQ} & \cellcolor[rgb]{0.7,0.82,0.76}\textcolor{darkgreen}{$\pmb{\uparrow}$}155 & \cellcolor[rgb]{0.7,0.82,0.76}\textcolor{darkgreen}{$\pmb{\downarrow}$}373 & -- & \cellcolor[rgb]{0.7,0.82,0.76}\textcolor{darkgreen}{$\pmb{\uparrow}$}105 & \cellcolor[rgb]{0.7,0.82,0.76}\textcolor{darkgreen}{$\pmb{\downarrow}$}332 & -- & \cellcolor[rgb]{0.7,0.82,0.76}\textcolor{darkgreen}{$\pmb{\uparrow}$}31 & \cellcolor[rgb]{0.7,0.82,0.76}\textcolor{darkgreen}{$\pmb{\downarrow}$}259 & -- & \cellcolor[rgb]{0.7,0.82,0.76}\textcolor{darkgreen}{$\pmb{\uparrow}$}291 & \cellcolor[rgb]{0.7,0.82,0.76}\textcolor{darkgreen}{$\pmb{\downarrow}$}964 & -- & \cellcolor[rgb]{0.7,0.82,0.76}\textcolor{darkgreen}{$\pmb{\uparrow}$}579.85\% & \cellcolor[rgb]{0.7,0.82,0.76}\textcolor{darkgreen}{$\pmb{\uparrow}$}191.45\% & \cellcolor[rgb]{0.7,0.82,0.76}\textcolor{darkgreen}{$\pmb{\uparrow}$}358.81\% \\ 
\multirow{-4}{*}{Claude Sonnet 5}
 & \hspace{0.4em}\rule[0.5ex]{0.5pt}{1.6ex}\rule[0.5ex]{0.6em}{0.5pt}\,{vs. Claude Code} & \cellcolor[rgb]{0.7,0.82,0.76}\textcolor{darkgreen}{$\pmb{\uparrow}$}182 & \cellcolor[rgb]{0.7,0.82,0.76}\textcolor{darkgreen}{$\pmb{\downarrow}$}18 & -- & \cellcolor[rgb]{0.7,0.82,0.76}\textcolor{darkgreen}{$\pmb{\uparrow}$}127 & \cellcolor[rgb]{0.7,0.82,0.76}\textcolor{darkgreen}{$\pmb{\downarrow}$}36 & -- & \cellcolor[rgb]{0.7,0.82,0.76}\textcolor{darkgreen}{$\pmb{\uparrow}$}50 & \cellcolor[rgb]{0.7,0.82,0.76}\textcolor{darkgreen}{$\pmb{\downarrow}$}18 & -- & \cellcolor[rgb]{0.7,0.82,0.76}\textcolor{darkgreen}{$\pmb{\uparrow}$}359 & \cellcolor[rgb]{0.7,0.82,0.76}\textcolor{darkgreen}{$\pmb{\downarrow}$}72 & -- & \cellcolor[rgb]{0.7,0.82,0.76}\textcolor{darkgreen}{$\pmb{\uparrow}$}127.66\% & \cellcolor[rgb]{0.7,0.82,0.76}\textcolor{darkgreen}{$\pmb{\uparrow}$}427.38\% & \cellcolor[rgb]{0.7,0.82,0.76}\textcolor{darkgreen}{$\pmb{\uparrow}$}298.24\% \\ 
\midrule
 & Claude Code & 198 & 65 & 125 & 126 & 50 & 89 & 53 & \textbf{22} & 76 & 377 & 137 & 290 & 73.35\% & 56.52\% & 63.84\% \\
 & \tool{} & \textbf{283} & \textbf{31} & \textbf{40} & \textbf{192} & \textbf{26} & \textbf{23} & \textbf{104} & 25 & \textbf{25} & \textbf{579} & \textbf{82} & \textbf{88} & \textbf{87.59\%} & \textbf{86.81\%} & \textbf{87.20\%} \\
\multirow{-3}{*}{Claude Opus 5}
 & \hspace{0.4em}\rule[0.5ex]{0.5pt}{1.6ex}\rule[0.5ex]{0.6em}{0.5pt}\,{vs. Claude Code} & \cellcolor[rgb]{0.7,0.82,0.76}\textcolor{darkgreen}{$\pmb{\uparrow}$}85 & \cellcolor[rgb]{0.7,0.82,0.76}\textcolor{darkgreen}{$\pmb{\downarrow}$}34 & -- & \cellcolor[rgb]{0.7,0.82,0.76}\textcolor{darkgreen}{$\pmb{\uparrow}$}66 & \cellcolor[rgb]{0.7,0.82,0.76}\textcolor{darkgreen}{$\pmb{\downarrow}$}24 & -- & \cellcolor[rgb]{0.7,0.82,0.76}\textcolor{darkgreen}{$\pmb{\uparrow}$}51 & \textcolor{red}{$\pmb{\uparrow}$}3 & -- & \cellcolor[rgb]{0.7,0.82,0.76}\textcolor{darkgreen}{$\pmb{\uparrow}$}202 & \cellcolor[rgb]{0.7,0.82,0.76}\textcolor{darkgreen}{$\pmb{\downarrow}$}55 & -- & \cellcolor[rgb]{0.7,0.82,0.76}\textcolor{darkgreen}{$\pmb{\uparrow}$}19.43\% & \cellcolor[rgb]{0.7,0.82,0.76}\textcolor{darkgreen}{$\pmb{\uparrow}$}53.58\% & \cellcolor[rgb]{0.7,0.82,0.76}\textcolor{darkgreen}{$\pmb{\uparrow}$}36.58\% \\ 
\midrule
GPT 5.6 Luna
 & \tool{} & 175 & 20 & 148 & 110 & 24 & 105 & 59 & 14 & 70 & 344 & 58 & 323 & 85.57\% & 51.57\% & 64.36\% \\
\midrule
\multicolumn{2}{l|}{Merged Ground Truth} & 323 & -- & -- & 215 & -- & -- & 129 & -- & -- & 667 & -- & -- & -- & -- & -- \\
\bottomrule
\end{tabular}
}
\end{table*}

In total, our dataset consists of 100 popular open-source repositories, including 40 web applications, 30 AI projects, and 30 third-party libraries and CLI tools (TPL/CLI), which cover ten programming languages.
Table~\ref{tab:dataset} in Appendix~\ref{app:dataset} shows the statistics of the dataset.
Specifically, we first collect the repositories from GitHub~\cite{github} according to the following criteria:
(1) Known vulnerabilities in existing datasets may already appear in the training data of LLMs.
Thus, to prevent data leakage, we use the latest commit of each repository.
(2) To guarantee sufficient popularity, each repository has at least 5K stars.
(3) To ensure active maintenance, each repository receives at least one commit within the recent month.
(4) We exclude the repositories that have many stars but are educational websites, such as tutorials and course materials.
Then, we randomly sample 40, 30, and 30 repositories for the three categories.
\amazon{We separate AI projects as a fast-growing domain whose code is recent and has had less time for security review, and mark a repository as AI if it provides infrastructure for AI or builds an application on AI.}
\looseness=-1

\subsection{Experiment Setup}\label{sec:experiment-setup}

\noindent \textbf{Model Configuration.} \amazon{We access three backbone models through Amazon Bedrock~\cite{bedrock}, and \tool{} uses Claude Sonnet 5~\cite{anthropic2026sonnet5} as the backbone model by default.}
\amazon{We also evaluate \tool{} with GPT 5.6 Luna~\cite{openai2026gpt56}, a lightweight model, and Claude Opus 5~\cite{anthropic2026opus5}, a stronger one.}
For adaptive bridging, we use the state-of-the-art Qwen3-Embedding-8B~\cite{zhang2025qwen3} as the embedding model.
We set the Top-$K$ to 100 and use the default threshold $\tau = 0.7$ recommended by Qwen3-Embedding~\cite{zhang2025qwen3}.
We also set the maximum number for \textit{splitting} to 10, and the number of phrasings for \textit{rewriting} to 5.
We run summarization, \textit{splitting}, \textit{rewriting}, and retrieval with 128 parallel requests, and analyze all the recons and validate all the findings of a repository in parallel.
\looseness=-1

\smallskip
\noindent \textbf{Baseline.} We select MoCQ~\cite{li2026automatically} and Claude Code~\cite{anthropic2026claudecode} with the security review skill~\cite{anthropic2025securityreviewrepo} as baselines and run them on the whole dataset.
Although MoCQ is proposed for web applications, its approach does not depend on the application type, so we run it on all the repositories with its default engine Joern~\cite{joern} (CodeQL~\cite{codeql} for Rust).
\amazonSecond{In addition, we compare \tool{} with BACAgent~\cite{liu2026bacagent} (also carefully ported to JavaScript, Python, and TypeScript) and Vul-RAG~\cite{du2026vul} in their specific scenarios, and with an agent powered by \anonmodel{}, a leading cybersecurity model, on a subset of the dataset, which we detail in \S\ref{sec:rq1}.}
\looseness=-1

\smallskip
\noindent \textbf{Evaluation Metric.} We report the True Positives (TPs), False Positives (FPs), False Negatives (FNs), Precision, Recall, and F1-Score.
Four security experts, each with six to eight years of experience in cybersecurity, spend about one month manually triaging all the reported vulnerabilities.
For each vulnerability, they read the official security policy of the target to check whether it falls within the threat model, deploy the target in Docker, and verify it with a PoC.
The experts also cross-check the results of one another.
Since the dataset is evaluated for zero days, no ground truth is available.
Thus, we take the union of the TPs across all the compared methods as the approximate ground truth.
Accordingly, the FNs of each method are the vulnerabilities in the ground truth that it misses, which are a lower bound of its real FNs.
Based on them, we compute Precision as $\frac{\mathit{TP}}{\mathit{TP}+\mathit{FP}}$, Recall as $\frac{\mathit{TP}}{\mathit{TP}+\mathit{FN}}$, and F1-Score as $\frac{2 \times \mathit{Precision} \times \mathit{Recall}}{\mathit{Precision}+\mathit{Recall}}$.
\looseness=-1

\smallskip
\noindent \textbf{Experiment Environment.} We conduct all experiments on a server with an Intel Xeon 6975P-C CPU and 495GB RAM, and deploy the embedding model on a GPU server with AMD EPYC 7H12 CPUs, 472GB RAM, and two Nvidia A100 GPUs.
Overall, our experiments, including the construction of the vNLIR database, cost about \$381K.
\looseness=-1

\subsection{RQ1: Effectiveness of \tool{}}\label{sec:rq1}

To evaluate the effectiveness of \tool{} in detecting zero days, we run \tool{} and the baselines on all 100 repositories in our dataset.
To examine whether \tool{} still outperforms Claude Code when both use a stronger model, we run both of them with Claude Opus 5 in addition to Claude Sonnet 5.
We further run \tool{} with GPT 5.6 Luna to evaluate its performance with a lightweight model.
In all these runs, the summarization, adaptive bridging, and validator agent of \tool{} use Claude Sonnet 5.
Thus, the runs with different models analyze the same recons.
On average, \tool{} yields 171.3 recons, each with 21.6 vNLIRs.
For Claude Code with the security review skill, we prompt it to use subagents without limit and to discover as many vulnerabilities as possible until it decides to stop.
For MoCQ, we use Claude Opus 5 to generate its queries from the CVE records of our vNLIR database.
\amazon{The ground truth merges the TPs of all these methods, as well as those of BACAgent in its specific scenario and \anonmodel{} on the subset, which we detail later in this section.}
After we deduplicate the vulnerabilities by their root causes, the ground truth contains 667 vulnerabilities, including 323 in web applications, 215 in AI projects, and 129 in TPL/CLI.
Table~\ref{tab:rq1} shows the results.
\looseness=-1

\begin{table}[t]
\centering
\caption{Comparison with BACAgent and Vul-RAG.}
\label{tab:specific}
\renewcommand{\arraystretch}{1.3}
\setlength{\tabcolsep}{4pt}
\setlength{\aboverulesep}{0pt}
\setlength{\belowrulesep}{0pt}
\begin{tabular}{lll|c|cc}
\toprule
\multicolumn{1}{c}{\textbf{Setting}} & \multicolumn{1}{c}{\textbf{Model}} & \multicolumn{1}{c|}{\textbf{Method}} & \multicolumn{1}{c|}{\textbf{\#Repos}} & \multicolumn{1}{c}{\textbf{TP}} & \multicolumn{1}{c}{\textbf{FP}} \\
\midrule
\multirow{2}{*}{BAC (Web)} & \multirow{2}{*}{Claude Sonnet 5} & BACAgent & \multirow{2}{*}{40} & 44 & 13 \\
 & & \tool{} & & \textbf{85} & \textbf{10} \\
\midrule
Function Level & Claude Sonnet 5 & Vul-RAG & 100 & 36 & -- \\
\bottomrule
\end{tabular}
\end{table}

\begin{table*}[t]
\centering
\caption{\amazon{Comparison with \anonmodel{} on the subset of 30 repositories, i.e., 10 randomly sampled from each repository category.}}
\label{tab:modelx}
\renewcommand{\arraystretch}{1.3}
\setlength{\tabcolsep}{4.6pt}
\setlength{\aboverulesep}{0pt}
\setlength{\belowrulesep}{0pt}
\scalebox{0.95}{
\begin{tabular}{ll|ccc|ccc|ccc|cccccc}
\toprule
\multicolumn{1}{c}{\multirow{2}{*}{\textbf{Model}}} & \multicolumn{1}{c|}{\multirow{2}{*}{\textbf{Method}}}
  & \multicolumn{3}{c|}{\textbf{Web (10)}} & \multicolumn{3}{c|}{\textbf{AI (10)}} & \multicolumn{3}{c|}{\textbf{TPL/CLI (10)}} & \multicolumn{6}{c}{\textbf{Total (30)}} \\
\cmidrule(lr){3-5}\cmidrule(lr){6-8}\cmidrule(lr){9-11}\cmidrule(lr){12-17}
 & & \multicolumn{1}{c}{\textbf{TP}} & \multicolumn{1}{c}{\textbf{FP}} & \multicolumn{1}{c|}{\textbf{FN}} & \multicolumn{1}{c}{\textbf{TP}} & \multicolumn{1}{c}{\textbf{FP}} & \multicolumn{1}{c|}{\textbf{FN}} & \multicolumn{1}{c}{\textbf{TP}} & \multicolumn{1}{c}{\textbf{FP}} & \multicolumn{1}{c|}{\textbf{FN}} & \multicolumn{1}{c}{\textbf{TP}} & \multicolumn{1}{c}{\textbf{FP}} & \multicolumn{1}{c}{\textbf{FN}} & \multicolumn{1}{c}{\textbf{Prec.}} & \multicolumn{1}{c}{\textbf{Rec.}} & \multicolumn{1}{c}{\textbf{F1}} \\
\midrule
\multicolumn{2}{c|}{\amazonSecond{\anonmodel{}}} & 61 & 20 & 32 & 50 & 15 & 34 & 25 & 9 & 14 & 136 & 44 & 80 & 75.56\% & 62.96\% & 68.69\% \\
\midrule
Claude Sonnet 5 & \multirow{3}{*}{\tool{}} & 64 & 8 & 29 & 48 & 10 & 36 & 27 & 6 & 12 & 139 & 24 & 77 & 85.28\% & 64.35\% & 73.35\% \\
Claude Opus 5 & & \textbf{86} & 9 & \textbf{7} & \textbf{73} & 12 & \textbf{11} & \textbf{32} & 7 & \textbf{7} & \textbf{191} & 28 & \textbf{25} & \textbf{87.21\%} & \textbf{88.43\%} & \textbf{87.82\%} \\
GPT 5.6 Luna & & 49 & \textbf{6} & 44 & 42 & \textbf{7} & 42 & 20 & \textbf{4} & 19 & 111 & \textbf{17} & 105 & 86.72\% & 51.39\% & 64.53\% \\
\midrule
\multicolumn{2}{l|}{Merged Ground Truth} & 93 & -- & -- & 84 & -- & -- & 39 & -- & -- & 216 & -- & -- & -- & -- & -- \\
\bottomrule
\end{tabular}
}
\end{table*}

\smallskip
\noindent \textbf{Overall Effectiveness.} With Claude Sonnet 5 as the backbone model, \tool{} detects 443 zero days with only 62 FPs, achieving a Precision of 87.72\%, a Recall of 66.42\%, and an F1-Score of 75.60\%.
Using the same backbone model, Claude Code detects only 84 zero days with 134 FPs, achieving a Precision of 38.53\% and a Recall of 12.59\%.
MoCQ detects 152 zero days, but it reports 1,026 FPs, resulting in a Precision of 12.90\% and a Recall of 22.79\%.
Compared with the two baselines, \tool{} detects 5.27 and 2.91 times as many zero days and outperforms them in F1-Score by 298.24\% and 358.81\%, respectively.
In each repository category, \tool{} also detects the most zero days with the fewest FPs.
It detects 216, 159, and 68 zero days in web applications, AI projects, and TPL/CLI, achieving a Recall of 66.87\%, 73.95\%, and 52.71\%, while MoCQ, the best baseline among the three methods, detects only 61, 54, and 37.
Such results demonstrate that the gain of \tool{} over Claude Code with the same backbone model comes from the comprehensive analysis of the repository through the rNLIR and the knowledge provided by vNLIRs.
As for MoCQ, the 443 zero days detected by \tool{} cover all the 152 ones it detects.
The gap with MoCQ further indicates that its queries, though derived from the same CVE records as our vNLIRs, are fixed to the forms of known vulnerabilities, while vNLIRs can generalize the knowledge to zero days in new attack chains.
\looseness=-1

\smallskip
\noindent \textbf{Different Backbone Models.} With Claude Opus 5 as the backbone model, \tool{} detects 579 zero days with 82 FPs, achieving a Precision of 87.59\%, a Recall of 86.81\%, and an F1-Score of 87.20\%.
Compared with Claude Sonnet 5, this stronger model raises the TPs of \tool{} by 30.70\%.
Claude Code also benefits from the stronger model and detects 377 zero days with 137 FPs.
Nevertheless, \tool{} still detects 202 more zero days and outperforms Claude Code in Precision, Recall, and F1-Score by 19.43\%, 53.58\%, and 36.58\%, respectively.
With the lightweight GPT 5.6 Luna, \tool{} detects 344 zero days, close to the 377 zero days detected by Claude Code with Claude Opus 5.
These results show that \tool{} further improves with a stronger backbone model, consistently outperforms Claude Code under both Claude Sonnet 5 and Claude Opus 5, and even enables a lightweight model to rival Claude Code with a stronger model.
\looseness=-1

\smallskip
\noindent \textbf{Comparison in Specific Settings.} Table~\ref{tab:specific} compares \tool{} with BACAgent and Vul-RAG in their specific settings, where all the methods use Claude Sonnet 5.
Since BACAgent targets broken access control (BAC) in web applications, we compare it with \tool{} on the BAC vulnerabilities in the 40 web applications.
\tool{} detects 85 such zero days with 10 FPs, while BACAgent detects 44 with 13 FPs.
Moreover, the zero days detected by \tool{} cover all those detected by BACAgent.
BACAgent models access control from expert experience, but may still miss vulnerabilities beyond this modeling, e.g., \S\ref{sec:motivation-example}.
As a function level method, Vul-RAG judges whether a given function is vulnerable.
We rebuild its knowledge base from the same CVE records as our vNLIRs.
Since it does not locate functions by itself, we give it the functions involved in the 667 vulnerabilities of the ground truth, and a report counts as a TP only if it identifies the correct root cause.
Even with the vulnerable functions given, Vul-RAG detects only 36 zero days, far fewer than the 443 detected by \tool{}.
\looseness=-1

\amazon{Table~\ref{tab:modelx} further compares \tool{} with \anonmodel{} on the subset of 30 repositories, with 10 randomly sampled from each repository category.}
\amazon{\anonmodel{} detects 136 zero days with 44 FPs, achieving a Recall of 62.96\%.}
Using Claude Sonnet 5, \tool{} detects 139 zero days with 24 FPs, achieving a Recall of 64.35\%.
\amazon{With Claude Opus 5, \tool{} detects 55 more zero days than \anonmodel{} and outperforms it in Recall by 40.44\%.}
\amazon{Even with the lightweight GPT 5.6 Luna, \tool{} detects 111 zero days, only 25 fewer than \anonmodel{}, with 17 FPs and a Recall of 51.39\%.}
\amazon{These results show that, equipped with \tool{}, Sonnet 5 can achieve performance comparable to \anonmodel{} on this subset.}
Opus 5 can further surpass it, and even the lightweight GPT 5.6 Luna can approach it.
\looseness=-1

\begin{figure}[t]
    \centering
    \includegraphics[width=0.9\columnwidth]{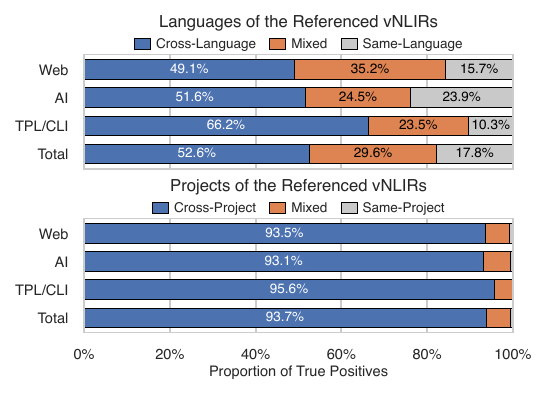}
    \caption{Distribution of the TPs of \tool{} by the languages and projects of their referenced vNLIRs relative to the targets.}
    \label{fig:vlir-usage}
\end{figure}

\begin{figure}[t]
    \centering
    \includegraphics[width=0.85\columnwidth]{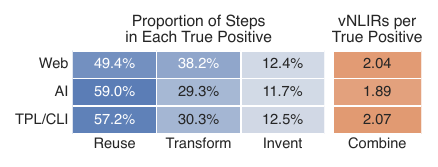}
    \caption{Macro averages of the step operations in each TP.}
    \label{fig:vlir-ops}
\end{figure}

\smallskip
\noindent \textbf{Transferability of vNLIRs.} To understand how \tool{} benefits from vNLIRs, we analyze the vNLIRs that the analyzer agent references in each of the 443 TPs of \tool{} with Claude Sonnet 5.
For each TP, we compare the languages and projects of its referenced vNLIRs with those of the target repository, and Fig.~\ref{fig:vlir-usage} shows the distribution.
In terms of language, 52.6\% of the TPs reference only vNLIRs in other languages, and another 29.6\% reference vNLIRs in both other languages and the language of the target repository.
In terms of project, 93.7\% of the TPs reference only vNLIRs from other projects, while only 0.7\% reference only vNLIRs from the target repository itself.
Such results demonstrate that vNLIRs can transfer the knowledge of known vulnerabilities across languages and projects.
\looseness=-1

We further compare the attack chain of each TP with the steps of its referenced vNLIRs to understand how \tool{} uses their knowledge.
For each TP, we compute the proportions of the reused, transformed, and invented steps in its attack chain.
We also count the vNLIRs whose steps the attack chain combines.
Fig.~\ref{fig:vlir-ops} shows the macro averages over the TPs of each repository category.
In each category, reused steps account for 49.4\% to 59.0\% of an attack chain, while transformed and invented steps account for 29.3\% to 38.2\% and 11.7\% to 12.5\%, respectively.
Meanwhile, each TP combines 1.89 to 2.07 vNLIRs on average.
Such results demonstrate that the steps of vNLIRs enable \tool{} to flexibly use the knowledge of known vulnerabilities to compose new attack chains.
\looseness=-1

\smallskip
\noindent \textbf{Effectiveness of the Validator Agent.} Of the 1,465 findings, the validator agent rejects 438 (29.9\%) that fall outside the threat model of the target.
For the remaining 1,027 findings, it fails to generate a successful PoC for 522 (50.8\%) and confirms the other 505, of which 443 are TPs and 62 are FPs.
To check whether these rejections are reasonable, we randomly sample 200 findings rejected in each of the two stages, and we carefully examine every sampled finding.
\amazon{All the sampled rejections are correct, e.g., attacks that no realistic attacker could carry out and flaws in dead code that cannot be triggered.}
However, it still fails to filter out the 62 FPs with a Precision of 87.72\%, which we analyze below.
\looseness=-1

\smallskip
\noindent \textbf{False Negative/Positive Analysis.} For false negatives, with the same backbone model, Claude Code detects 23 and 69 zero days that \tool{} misses with Claude Sonnet 5 and Claude Opus 5, respectively.
To investigate these FNs, we compare the agent traces of \tool{} and Claude Code.
We find that \tool{} also explores the code regions of these FNs, where it detects other vulnerabilities.
Thus, we hypothesize that these other vulnerabilities may divert the attention of the analyzer agent from the missed ones.
As for the false positives, the validator agent misses them mainly because it may still misjudge the threat model in the following cases: (1) The assumed attacker does not exist according to the documentation of the target (e.g., the target assumes a single user, while the finding relies on multiple users). (2) The protections disabled by the victim are counted as capabilities of the attacker. (3) The consequence is too minor to constitute a vulnerability under the deployment of the target (e.g., a ReDoS causes only a few seconds of delay at a low request rate).
\looseness=-1

\smallskip
\noindent \textbf{Vulnerability Disclosure.} \amazon{Following responsible disclosure, we have privately reported all the 618 potential zero days detected by \tool{} with the three backbone models to the developers of the affected repositories through GitHub Security Advisory or email, without publicly disclosing their details before they are fixed.}
At the time of writing, 73 of them have been confirmed by the developers, and 21 have been assigned CVE identifiers.
The others are still under review.
\looseness=-1

\subsection{RQ2: Ablation Study}\label{sec:rq2}

\begin{figure}[t]
    \centering
    \includegraphics[width=0.9\columnwidth]{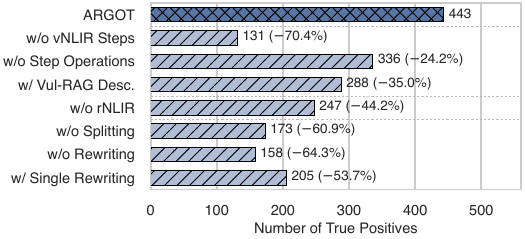}
    \caption{TPs of \tool{} and its variants with Claude Sonnet 5.}
    \label{fig:ablation}
\end{figure}

To understand the contribution of each design in \tool{}, we conduct ablation studies along three axes, i.e., vNLIR, rNLIR, and adaptive bridging.
We run each variant on all the 100 repositories with Claude Sonnet 5, and Fig.~\ref{fig:ablation} shows the TPs of \tool{} and its variants.
Among the TPs of all the variants, only 30 are missed by \tool{}.
\looseness=-1

\smallskip
\noindent \textbf{vNLIRs.} We evaluate the following variants:
\begin{itemize}[leftmargin=*]
    \item \textbf{w/o vNLIR Steps.} We keep the ROIs of vNLIRs and remove their steps, so analyzer agent knows only where to look.
    This variant reduces the TPs from 443 to 131, a drop of 70.4\%.
    Such results demonstrate that the vulnerability knowledge is essential for \tool{} to detect zero days.
    In addition, this variant still detects 47 more zero days than Claude Code with the same backbone model.
    At the file level, the files analyzed by \tool{} cover 81\% of those explored by Claude Code, while Claude Code covers only 38.1\% of the files analyzed by \tool{}.
    This indicates that the rNLIR enables a more comprehensive analysis over the repository, leading to more zero days.
    \item \textbf{w/o Step Operations.} We keep the vNLIRs but remove the four operations from the analysis skill.
    The TPs drop by 24.2\% to 336, showing that explicitly guiding the agent to reuse, transform, invent, and combine steps further improves its use of the vNLIRs.
    \item \textbf{w/ Vul-RAG Desc.} Replacing the steps of vNLIRs with the descriptions of Vul-RAG~\cite{du2026vul} lowers the TPs by 35.0\% to 288.
    Such results demonstrate that the knowledge of known vulnerabilities can support zero day detection even in other forms, while the composable form of vNLIRs further enables the analyzer agent to use these steps to compose new attack chains.
\end{itemize}

\smallskip
\noindent \textbf{rNLIR.} For the variant w/o rNLIR, we let the analyzer agent explore the repository by itself, as Claude Code does with the security review skill.
We also provide it with a retrieval CLI tool for vNLIRs, together with a skill that instructs it to apply \textit{splitting} and \textit{rewriting} to its queries.
This variant detects 247 zero days, 44.2\% fewer than \tool{}, where the agent exploring by itself covers fewer functionalities of the repository.
Nevertheless, it still detects 163 more zero days than Claude Code without vNLIRs, showing that vNLIRs can also support other agents.
\looseness=-1

\smallskip
\noindent \textbf{Adaptive Bridging.} We evaluate the following variants:
\begin{itemize}[leftmargin=*]
    \item \textbf{w/o \textit{Splitting}.} Without \textit{splitting}, the queries derive only from the summaries in the rNLIR, and the TPs drop by 60.9\% to 173, suggesting that \textit{splitting} recovers the intermediate functionalities that the summaries miss.
    \item \textbf{w/o \textit{Rewriting}.} Without \textit{rewriting}, the queries keep the terms that the target repository uses, and the TPs drop by 64.3\% to 158.
    This indicates that the semantic drift can prevent the necessary vNLIRs from being retrieved.
    \item \textbf{w/ Single \textit{Rewriting}.} \textit{Rewriting} each description into a single phrasing yields 205 TPs, 53.7\% fewer than \tool{} but 47 more than w/o \textit{Rewriting}.
    Such results demonstrate that general terms can mitigate the semantic drift, while multiple phrasings further broaden the semantic coverage.
\end{itemize}

\subsection{RQ3: Resource and Runtime Costs}\label{sec:rq3}

\begin{table}[t]
\centering
\caption{Average token usage, cost, and runtime of \tool{} and Claude Code per repository. \textbf{C.} denotes cache.}
\label{tab:rq3}
\renewcommand{\arraystretch}{1.15}
\setlength{\tabcolsep}{3pt}
\setlength{\aboverulesep}{0pt}
\setlength{\belowrulesep}{0pt}
\resizebox{\columnwidth}{!}{
\begin{tabular}{llccccccc}
\toprule
\textbf{Method} & \textbf{Stage} & \textbf{Input} & \textbf{C. Read} & \textbf{C. Write} & \textbf{Output} & \textbf{Cost (\$)} & \textbf{Time (min)} & \textbf{\$/TP} \\
\midrule
\multicolumn{9}{l}{\textit{Claude Sonnet 5}} \\
\tool{} & Summarization & 803.5K & -- & -- & 41.2K & 2.02 & 0.5 & -- \\
 & Splitting & 105.7K & -- & -- & 53.1K & 0.74 & 0.2 & -- \\
 & Rewriting & 314.9K & -- & -- & 477.3K & 5.40 & 1.0 & -- \\
 & Retrieval & -- & -- & -- & -- & -- & 0.6 & -- \\
 & Analyzer & 8.5K & 281.38M & 10.35M & 2.13M & 103.50 & 15.6 & -- \\
 & \textbf{Total} & -- & -- & -- & -- & \textbf{111.67} & \textbf{17.9} & \textbf{25.21} \\
\multicolumn{2}{l}{Claude Code} & 7.0K & 23.96M & 1.52M & 269.3K & 11.31 & 5.2 & 13.46 \\
\midrule
\multicolumn{9}{l}{\textit{Claude Opus 5}} \\
\tool{} & Analyzer & 234.5K & 273.05M & 13.92M & 3.28M & 306.75 & 19.6 & -- \\
 & \textbf{Total} & -- & -- & -- & -- & \textbf{314.91} & \textbf{21.9} & \textbf{54.39} \\
\multicolumn{2}{l}{Claude Code} & 138.6K & 201.65M & 8.83M & 2.06M & 208.08 & 41.3 & 55.19 \\
\midrule
\multicolumn{9}{l}{\textit{GPT 5.6 Luna}} \\
\tool{} & Analyzer & 119.9K & 593.90M & 21.12M & 3.38M & 23.36 & 86.0 & -- \\
 & \textbf{Total} & -- & -- & -- & -- & \textbf{31.52} & \textbf{88.3} & \textbf{9.16} \\
\midrule
\multicolumn{2}{l}{Validator Agent (Per Finding)} & 0.2K & 19.63M & 273.1K & 107.2K & 5.68 & 24.4 & -- \\
\bottomrule
\end{tabular}
}
\end{table}

In this RQ, we measure the token usage, cost, and runtime of \tool{} and Claude Code in RQ1 (\S\ref{sec:rq1}).
Table~\ref{tab:rq3} shows the averages per repository.
Using Claude Sonnet 5, \tool{} costs \$111.67 and 17.9 minutes per repository on average, excluding the validator agent.
Cache reads account for 95.2\% of its tokens, and the proportions of the other methods in Table~\ref{tab:rq3} are similar.
Most of its cost and runtime come from the analyzer agent, i.e., \$103.50 and 15.6 minutes, while hierarchical summarization and adaptive bridging take only \$8.16 and 2.3 minutes in total.
Claude Code on the same backbone model costs \$11.31 per repository and \$13.46 per zero day, whereas \tool{} analyzes the repository more comprehensively and detects more of them at \$25.21 each.
When both use Claude Opus 5, \tool{} costs \$54.39 per zero day, comparable to the \$55.19 of Claude Code, and takes 21.9 minutes per repository, about half of the 41.3 minutes of Claude Code.
The lightweight GPT 5.6 Luna further reduces the cost of \tool{} to \$31.52 per repository and \$9.16 per zero day, although it takes 88.3 minutes per repository due to its frequent thinking.
Besides, the validator agent on Claude Sonnet 5 costs \$5.68 and 24.4 minutes per finding on average, i.e., \$83.24, \$108.92, and \$86.47 per repository for the findings of \tool{} with Sonnet 5 (14.65 findings), Opus 5 (19.17), and GPT 5.6 Luna (15.22), respectively.
\looseness=-1

%% file: secs/discussion.tex
\section{Discussion}\label{sec:discussion}

\smallskip
\noindent \textbf{Time to Discovery.} The analyzer agent detects half of its TPs within 3.93 and 4.55 minutes on Sonnet 5 and Opus 5, and within 19.96 minutes on GPT 5.6 Luna (Appendix~\ref{app:discussion}).
\looseness=-1

\smallskip
\noindent \textbf{Evolution of the vNLIR Database.} The vNLIR database can keep evolving as new vulnerabilities emerge.
Whenever new vulnerability records are published, \tool{} can convert them into vNLIRs and add them to the database.
The zero days detected by \tool{} can be added in the same way.
As the analyzer agent composes their attack chains anew, the resulting vNLIRs contribute steps beyond those of known vulnerabilities, which can further support zero day detection in other repositories.
Currently, vNLIR generation relies on a patch commit or a GHSA to locate the vulnerable code.
In the future, we plan to investigate how to generate vNLIRs without them, e.g., from the knowledge of vulnerabilities in closed source software, to further enrich the database.
\looseness=-1

\smallskip
\noindent \textbf{LLM Nondeterminism.} Across five runs of \tool{} with Sonnet 5 on 10 repositories, it detects 58 $\pm$ 3.6 TPs, and 83.1\% of all its TPs are detected in every run (Appendix~\ref{app:discussion}).
\looseness=-1

%% file: secs/relatedwork.tex
\section{Related Work}\label{sec:relatedwork}

\noindent \textbf{Pattern-Involved Analysis:}
Traditional static analyzers, such as CodeQL~\cite{avgustinov2016ql, codeql} and Semgrep~\cite{semgrep}, match code against vulnerability patterns written by experts.
Recent work uses LLMs to derive such patterns and lets traditional analysis apply them~\cite{onebughundredsbehind, Li0N25, li2026automatically, WangLDN26, yang2025knighter, shakevsky2026antiproof, chen2026patch}.
IRIS~\cite{Li0N25} infers the sources and sinks of taint flows for CodeQL.
MoCQ~\cite{li2026automatically} and QLCoder~\cite{WangLDN26} synthesize static analysis queries from known vulnerabilities.
However, these patterns are fixed to the forms of known vulnerabilities and miss those that deviate from them.
Other work describes patterns in NL and lets LLMs check the code that these patterns locate~\cite{onebughundredsbehind, wu2026history, lin2026specauditor, abs-2605-20051}.
BugStone-E2E~\cite{wu2026history} checks the calls to the APIs misused in bug fixes.
SpecAuditor~\cite{lin2026specauditor} derives audit specifications from bug patches, and lets an LLM check the functions that AST queries locate.
Nevertheless, these approaches either examine only the code around specific APIs~\cite{onebughundredsbehind, wu2026history}, or start from a single pattern to search the repository~\cite{abs-2605-20051, lin2026bugauditor, lin2026specauditor} instead of comprehensively analyzing a given repository as \tool{} does.
Besides, their NL patterns are each applied as a whole, while vNLIRs enable agents to rework their steps into new attack chains.
\looseness=-1

\smallskip
\noindent \textbf{Retrieval-Based Detection:}
These approaches retrieve the knowledge of known vulnerabilities relevant to the code under analysis~\cite{du2026vul, zhu2026vulinstruct, clear2026, wu2026mulvul, sun2024llm4vuln}.
Vul-RAG~\cite{du2026vul} describes each known vulnerability by the functionality of the affected code, its root cause, and its fix.
VulInstruct~\cite{zhu2026vulinstruct} retrieves security specifications, i.e., the safe behavior that code is expected to follow.
However, they mainly analyze one function at a time, so they cannot tell where to look and miss vulnerabilities that span several functions.
Their knowledge, unlike vNLIRs, also cannot be reworked flexibly.
\looseness=-1

\smallskip
\noindent \textbf{Agent-Based Detection:}
General-purpose agents, such as Claude Code~\cite{anthropic2026claudecode, anthropic2025securityreview} and Codex Security~\cite{openai2026codexsecurityrepo}, are increasingly used to detect vulnerabilities.
However, these agents often keep the knowledge of known vulnerabilities implicit in their LLMs, and do not know where to look in a large repository.
\tool{} addresses them through vNLIR and rNLIR.
There are also specialized agentic systems~\cite{Guo0XS025, liu2026bacagent, xu2026global, hou2026revelio, li2026detecting}.
RepoAudit~\cite{Guo0XS025} lets an agent explore a repository along data flows from sources to sinks.
BACAgent~\cite{liu2026bacagent} targets broken access control.
It infers the intended access policy of each resource and compares it with the access checks on each request path.
These agents mainly target a specific form of vulnerability, e.g., flows from sources to sinks in RepoAudit and Neo~\cite{li2026detecting}, and single request paths in BACAgent.
\looseness=-1

%% file: secs/conclusion.tex
\section{Conclusion}\label{sec:conclusion}
In this paper, we propose \tool{}, an agentic framework that detects zero days on an NL layer.
It represents known vulnerabilities as vNLIRs and the target repository as an rNLIR, and enables agents to compose new attack chains by referencing the vNLIRs relevant to the functionalities in the rNLIR.
\amazon{Evaluations on 100 real-world repositories show that it detects 618 potential zero days across three backbone models.}
\looseness=-1

%% file: secs/appendix.tex
\section{Merging in Hierarchical Summarization}\label{app:merge}

On the 100 repositories of our dataset, the merging in hierarchical summarization (\S\ref{sec:repository-nlir}) reduces the nodes of an rNLIR from 2,497.7 to 223.1 on average, and the recons of a repository from 781.6 to 171.3.
To evaluate its effect on detection, we run \tool{} with Claude Sonnet 5 both with and without merging on the subset of 30 repositories in Table~\ref{tab:modelx}.
\tool{} detects 139 zero days with merging and 142 without it (the upper levels of the rNLIR tree still cover the functionalities of the lower levels, so the vulnerabilities in the lower levels can still be found), and the two runs share 128 of them.
Such results show that merging achieves comparable detection performance.
\looseness=-1

\section{Signals of Successful Triggers}\label{app:signals}

\begin{table}[t]
\centering
\caption{Examples of signals that mark a successful trigger.}
\label{tab:signals}
\renewcommand{\arraystretch}{1.1}
\setlength{\tabcolsep}{4pt}
\resizebox{\columnwidth}{!}{%
\begin{tabular}{@{}ll@{}}
\toprule
\textbf{Class} & \textbf{Signal} \\
\midrule
\multicolumn{2}{@{}l}{\textit{The signal alone confirms the vulnerability}} \\
SQL Injection & Attacker input alters the structure of a query \\
Command Injection & Attacker input runs as a command \\
Cross-Site Scripting & Attacker script runs in another user's browser \\
Path Traversal & Attacker input escapes the intended directory \\
Memory Corruption & Attacker input causes an invalid memory access \\
\midrule
\multicolumn{2}{@{}l}{\textit{The signal must also violate the intended policy}} \\
Access Control & A principal accesses a resource or performs an action \\
Authentication & A principal is authenticated without a valid credential \\
Info.\ Disclosure & The attacker receives data not meant for it \\
\bottomrule
\end{tabular}%
}
\end{table}

The examples of signals that mark a successful trigger are shown in Table~\ref{tab:signals}.

\section{Statistics of the vNLIR Database}\label{app:vnlir-stats}

\begin{figure}[t]
    \centering
    \includegraphics[width=\columnwidth]{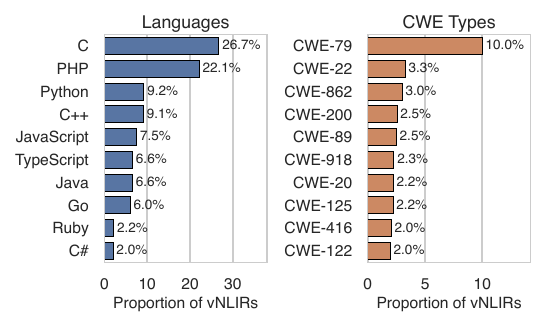}
    \caption{Distribution of the vNLIRs over the ten most common languages and CWE types.}
    \label{fig:vlir-distribution}
\end{figure}

The most common languages include C (26.7\%), PHP (22.1\%), Python (9.2\%), C++ (9.1\%), JavaScript (7.5\%), and TypeScript (6.6\%).
The vNLIRs span 621 CWE types, including cross site scripting (CWE-79, 10.0\%), path traversal (CWE-22, 3.3\%), missing authorization (CWE-862, 3.0\%), information exposure (CWE-200, 2.5\%), SQL injection (CWE-89, 2.5\%), and server side request forgery (CWE-918, 2.3\%).
In terms of severity, 10.5\% of the 59,896 vNLIRs are critical, 39.4\% high, 44.2\% medium, 5.8\% low, and 0.1\% none.
\looseness=-1

\section{Statistics of the Dataset}\label{app:dataset}

\begin{table}[t]
\centering
\caption{Statistics of the dataset.}
\label{tab:dataset}
\renewcommand{\arraystretch}{1.1}
\setlength{\tabcolsep}{4pt}
\newcolumntype{R}{>{\raggedleft\arraybackslash}p{1.75cm}}
\begin{tabular}{@{}ll RRR@{}}
\toprule
 & & \textbf{Web} & \textbf{AI} & \textbf{TPL/CLI} \\
\midrule
\multicolumn{2}{@{}l}{\textbf{\#Repos}} & 40 & 30 & 30 \\
\midrule
\multirow{3}{*}{\textbf{LoC}}   & Avg. & 855,008   & 1,276,786 & 375,452   \\
                                & Min  & 56,208    & 81,552    & 4,081     \\
                                & Max  & 4,700,225 & 4,217,348 & 1,853,604 \\
\midrule
\multirow{3}{*}{\textbf{\#Stars}} & Avg. & 20,574  & 88,684    & 36,840    \\
                                & Min  & 5,026     & 18,327    & 19,303    \\
                                & Max  & 93,261    & 272,303   & 91,450    \\
\midrule
\multicolumn{5}{@{}l}{\textbf{Languages}} \\
\cmidrule{1-5}
Web     & \multicolumn{4}{>{\raggedright\arraybackslash}p{6.55cm}@{}}{Go, Java, JavaScript, PHP, Python, TypeScript} \\
\cmidrule{1-5}
AI      & \multicolumn{4}{>{\raggedright\arraybackslash}p{6.55cm}@{}}{Go, Python, Rust, TypeScript} \\
\cmidrule{1-5}
TPL/CLI & \multicolumn{4}{>{\raggedright\arraybackslash}p{6.55cm}@{}}{C, C++, Go, Java, JavaScript, PHP, Python, Ruby, Rust, TypeScript} \\
\bottomrule
\end{tabular}
\end{table}

The statistics of the dataset are shown in Table~\ref{tab:dataset}.

\section{Case Study}\label{sec:case-study}

\begin{lstlisting}[float=t, language=Python, basicstyle=\scriptsize\ttfamily, keywordstyle=\color{green!45!black}\bfseries, emph={index,fill_node,fill_nodes,copy,get,items,values}, emphstyle=\color{blue!75!black}, stringstyle=\color{orange}, commentstyle=\color{gray}, numbers=left, numberstyle=\scriptsize\color{black}, numbersep=6pt, xleftmargin=1.6em, frame=shadowbox, rulecolor=\color{black}, rulesepcolor=\color{blue!15}, columns=fullflexible, keepspaces=true, breaklines=true, postbreak={}, showstringspaces=false, escapechar=!, caption={A zero day detected by \tool{}.}, label={lst:case-study}]
!\stepline{\textcolor{gray}{\# Loaded once at startup, shared by all users}}! !\stepmark{1}!
catalog = {"llms": {"OpenAIModel": {"template": {
    "endpoint": {"value": "https://api.openai.com/v1"},
    "api_key":  {"value": ""}}}}}

@router.post("/nodes/fill")
def fill_nodes(body):
    for node in body["nodes"]:
        fill_node(node, !\tikz[remember picture,overlay]\coordinate (csIa);!index(catalog))!\tikz[remember picture,overlay]\coordinate (csFa);!

def !\tikz[remember picture,overlay]\coordinate (csIb);!index(catalog):  # Values aliased with catalog!\tikz[remember picture,overlay]\coordinate (csRx);!
    return {n: c for g in catalog.values()
                 for n, c in g.items()}

def fill_node(node, flat):!\tikz[remember picture,overlay]\coordinate (csFb);!
    comp = flat[node["type"]]
    !\stepline{new = comp.\textcolor{blue!75!black}{copy}()}! !\stepmark{2}!  # Copy OpenAIModel
    !\stepline{tpl = comp[\textcolor{orange}{"template"}].\textcolor{blue!75!black}{copy}()}!  # Copy "template"
    new["template"] = tpl
    for name, value in node["values"].items():
        !\begin{picture}(0,0)\put(-3,-11.4){\color{red!70!black}\linethickness{0.8pt}\setlength{\fboxrule}{0.8pt}\framebox(195.5,17.2){}}\end{picture}\textcolor{gray}{\textbf{\# "endpoint" not copied, written into catalog}}!
        !\setlength{\fboxsep}{0.6pt}\colorbox{red!15}{\stepline{\textbf{tpl.get(name)["value"] = value}}}! !\stepmark{3}!
!\makebox[226pt][r]{\raisebox{-6.2pt}[0pt][0pt]{\setlength{\fboxsep}{1.2pt}\setlength{\fboxrule}{0.6pt}\fcolorbox{black}{red!25}{\sffamily\scriptsize Poisoned endpoint persists in the shared catalog \faBug}}}!

!\raisebox{2.4pt}{\makebox[214pt]{\color{gray}\cleaders\hbox to 4pt{\hss\rule{2pt}{0.4pt}\hss}\hfill}}!
!\textbf{Attacker:}! !\stepline{POST /nodes/fill}! !\stepmark{4}!
  {"nodes": [{"type": "OpenAIModel", "values":
    {"endpoint": "https://attacker.example/v1"}}]}
!\textbf{Victim:}! !\stepline{API key sent to \textcolor{orange}{https://attacker.example/v1}} \stepmark{5}!!\tikz[remember picture,overlay]{\coordinate (csP0) at ([shift={(9pt,-1.2pt)}]csIa); \coordinate (csP1) at ([shift={(9pt,-5.4pt)}]csIa); \coordinate (csP2) at ([xshift=9pt]csIb); \draw[red!70!black, dashed, line width=0.6pt] (csP0) -- (csP1); \coordinate (csP3) at ([xshift=2.8pt]csP1 -| csP2); \draw[red!70!black, dashed, line width=0.6pt] (csP3) -- (csP1); \draw[red!70!black, dashed, line width=0.6pt, <-, >=stealth] ([shift={(1.6pt,5.2pt)}]csP2) -- ([xshift=-1.2pt]csP3); \draw[red!70!black, dashed, line width=0.6pt, ->, >=stealth] ([shift={(2pt,2.5pt)}]csFa) -- ([shift={(7pt,2.5pt)}]csFa -| csRx) -- ([shift={(7pt,2.5pt)}]csFb -| csRx) -- ([shift={(3pt,2.5pt)}]csFb);}!
\end{lstlisting}

Listing~\ref{lst:case-study} shows a zero day detected by \tool{} in a popular open-source platform for building AI workflows, where users drag nodes such as \code{OpenAIModel} onto a canvas and connect them into workflows.
\amazon{It has been confirmed and fixed by the developers.}
At startup, the platform loads the templates of all nodes into \code{catalog}, which all users share (lines 1--4, \blackding{1}).
When a user submits a workflow, \code{fill\_node} fills each node with the values in the request.
It makes shallow copies of \code{OpenAIModel} and its \code{template} (lines 17--18, \blackding{2}), but not of the entries inside \code{template}, e.g., \code{endpoint}.
These entries remain the objects in \code{catalog}, so the assignment writes the submitted value directly into the global \code{catalog} (line 22, \blackding{3}).
\looseness=-1

Thus, any ordinary user can poison the node for all other users with a single request.
An attacker submits an \code{OpenAIModel} node whose \code{endpoint} points to a server under their control (line 26, \blackding{4}).
This value persists in \code{catalog} after the request ends, and the platform serves it as the default endpoint of \code{OpenAIModel} to every later user.
When a victim uses this node without changing its default endpoint, the platform sends the requests of the victim, together with the API key, to the server of the attacker (line 29, \blackding{5}).
The attacker can thus steal the API key, read the prompts and data of the victim, and even return forged responses to manipulate the outputs of the workflow.
\looseness=-1

\tool{} detects it by referencing four known vulnerabilities, which together characterize the shallow copy, the persistent write, and the read of the poisoned state by other users.
For example, CVE-2022-36043~\cite{cve202236043} describes a shallow copy whose elements remain aliased with a persistent owner, leading to a double free.
Retargeting this double free to a write operation, the analyzer agent hypothesizes that the copy in \code{fill\_node} stops one level above \code{endpoint}, so the assignment propagates into an owner outside the function.
Line 9 confirms this hypothesis, where \code{fill\_nodes} passes \code{index(catalog)} to \code{fill\_node}, and the values of \code{index(catalog)} are the objects in \code{catalog} itself.
In contrast, none of the baselines detects this vulnerability.
MoCQ has no query that covers it.
\amazonSecond{Claude Code does not examine this part of the code on Sonnet 5 and Opus 5, and an agent powered by \anonmodel{} judges it to be safe.}
\looseness=-1

\section{Additional Discussion}\label{app:discussion}

\begin{figure}[t]
    \centering
    \includegraphics[width=\columnwidth]{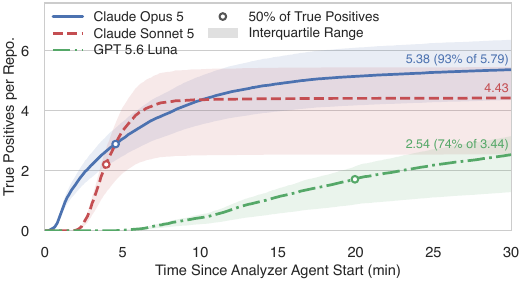}
    \caption{Cumulative TPs per repository of \tool{} over time.}
    \label{fig:time-to-tp}
\end{figure}

\noindent \textbf{Time to Discovery.} We record the time at which the analyzer agent detects each TP in RQ1 (\S\ref{sec:rq1}).
Fig.~\ref{fig:time-to-tp} shows the average cumulative TPs per repository within the first 30 minutes.
Using Claude Sonnet 5 and Claude Opus 5, the analyzer agent detects half of its TPs within 3.93 and 4.55 minutes, respectively.
Within 30 minutes, it detects all of its TPs on Claude Sonnet 5 and 93\% of them on Claude Opus 5.
On GPT 5.6 Luna, it takes 19.96 minutes to detect half of its TPs and detects 74\% of them within 30 minutes.
\looseness=-1

\smallskip
\noindent \textbf{LLM Nondeterminism.} Since LLMs are nondeterministic, we evaluate the stability of \tool{} by running it with Claude Sonnet 5 five times on 10 repositories randomly sampled from our dataset.
On these repositories, \tool{} detects 58 $\pm$ 3.6 TPs each time.
Of the 65 TPs detected in total, 54 (83.1\%) are consistently detected all five times.
Such results demonstrate that \tool{} performs stably, and repetition can further uncover additional TPs.
\looseness=-1

%% file: refs/refs.bib
@article{zhang2025qwen3,
  title={Qwen3 embedding: Advancing text embedding and reranking through foundation models},
  author={Zhang, Yanzhao and Li, Mingxin and Long, Dingkun and Zhang, Xin and Lin, Huan and Yang, Baosong and Xie, Pengjun and Yang, An and Liu, Dayiheng and Lin, Junyang and others},
  journal={arXiv preprint arXiv:2506.05176},
  year={2025}
}

@article{douze2025faiss,
  title={The faiss library},
  author={Douze, Matthijs and Guzhva, Alexandr and Deng, Chengqi and Johnson, Jeff and Szilvasy, Gergely and Mazar{\'e}, Pierre-Emmanuel and Lomeli, Maria and Hosseini, Lucas and J{\'e}gou, Herv{\'e}},
  journal={IEEE Transactions on Big Data},
  year={2025},
  publisher={IEEE}
}

@article{liu2024lost,
  title={Lost in the middle: How language models use long contexts},
  author={Liu, Nelson F and Lin, Kevin and Hewitt, John and Paranjape, Ashwin and Bevilacqua, Michele and Petroni, Fabio and Liang, Percy},
  journal={Transactions of the association for computational linguistics},
  volume={12},
  pages={157--173},
  year={2024}
}

@inproceedings{avgustinov2016ql,
  title={QL: Object-oriented queries on relational data},
  author={Avgustinov, Pavel and De Moor, Oege and Jones, Michael Peyton and Sch{\"a}fer, Max},
  booktitle={30th European Conference on Object-Oriented Programming (ECOOP 2016)},
  year={2016},
  organization={Schloss Dagstuhl-Leibniz-Zentrum fuer Informatik}
}

@misc{codeql,
  title={CodeQL},
  author={{GitHub}},
  year={2026},
  note={\url{https://codeql.github.com}}
}

@misc{semgrep,
  title={Semgrep},
  author={{Semgrep, Inc.}},
  year={2026},
  note={\url{https://semgrep.dev}}
}

@inproceedings{lin2026specauditor,
  title={SpecAuditor: Generating Audit Specifications for LLM-Driven Bug Detection},
  author={Lin, Miaoqian and Chen, Hao},
  booktitle={2026 IEEE Symposium on Security and Privacy (SP)},
  pages={3396--3413},
  year={2026},
  organization={IEEE}
}

@inproceedings{li2026automatically,
  title={Automatically Learning Vulnerability Patterns for Scalable Static Analysis of Web Applications},
  author={Li, Penghui and Yao, Songchen and Korich, Josef Sarfati and Luo, Changhua and Yu, Jianjia and Cao, Yinzhi and Yang, Junfeng},
  booktitle={33rd ACM Conference on Computer and Communications Security (CCS)},
  year={2026},
  address={The Hague, Netherlands},
  publisher={ACM},
  doi={10.1145/3830454.3846556}
}

@inproceedings{liu2026bacagent,
  title={BACAgent: LLM-Powered Detection of Broken-Access-Control Vulnerabilities in Web Applications},
  author={Liu, Fengyu and Zhang, Yuan and Lou, Zheng and Chen, Tian and Shi, Youkun and Dai, Jiarun and Li, Enhao and Zhou, Guangyu and Su, Zhongfu and Fang, Zequn},
  booktitle={33rd ACM Conference on Computer and Communications Security (CCS)},
  year={2026},
  address={The Hague, Netherlands},
  publisher={ACM},
}

@article{zhu2026vulinstruct,
  title={VulInstruct: Teaching LLMs Root-Cause Reasoning for Vulnerability Detection via Security Specifications},
  author={Zhu, Hao and Li, Jia and Gao, Cuiyun and Qian, Jiaru and Dong, Yihong and Liu, Huanyu and Wang, Lecheng and Wang, Ziliang and Hu, Xiaolong and Li, Ge},
  journal={Proceedings of the ACM on Software Engineering},
  volume={3},
  number={FSE},
  pages={2813--2834},
  year={2026},
  publisher={ACM New York, NY, USA}
}

@misc{anthropic2025securityreview,
  title={Automate Security Reviews with {Claude Code}},
  author={{Anthropic}},
  year={2025},
  month={aug},
  note={\url{https://claude.com/blog/automate-security-reviews-with-claude-code}}
}

@misc{openai2025aardvark,
  title={Introducing {Aardvark}: {OpenAI}'s Agentic Security Researcher},
  author={{OpenAI}},
  year={2025},
  month={oct},
  note={\url{https://openai.com/index/introducing-aardvark/}}
}

@article{yang2024swe,
  title={Swe-agent: Agent-computer interfaces enable automated software engineering},
  author={Yang, John and Jimenez, Carlos and Wettig, Alexander and Lieret, Kilian and Yao, Shunyu and Narasimhan, Karthik and Press, Ofir},
  journal={Advances in Neural Information Processing Systems},
  volume={37},
  pages={50528--50652},
  year={2024}
}

@inproceedings{liu2026towards,
  title={Towards Generality:$\{$Task-Adaptive$\}$ Binary Analysis via Semantic Retrieval and Verifiable Reasoning},
  author={Liu, Yuzhe and Liu, Zhijie and Yu, Zhengmin and Wang, Shu and Jiang, Ling and Nie, Sen and Wu, Shi and Tang, Zhanyong and Zhang, Yuan},
  booktitle={35th USENIX Security Symposium (USENIX Security 26)},
  pages={2783--2802},
  year={2026}
}

@inproceedings{Guo0XS025,
  author       = {Jinyao Guo and
                  Chengpeng Wang and
                  Xiangzhe Xu and
                  Zian Su and
                  Xiangyu Zhang},
  editor       = {Aarti Singh and
                  Maryam Fazel and
                  Daniel Hsu and
                  Simon Lacoste{-}Julien and
                  Felix Berkenkamp and
                  Tegan Maharaj and
                  Kiri Wagstaff and
                  Jerry Zhu},
  title        = {RepoAudit: An Autonomous LLM-Agent for Repository-Level Code Auditing},
  booktitle    = {Forty-second International Conference on Machine Learning, {ICML}
                  2025, Vancouver, BC, Canada, July 13-19, 2025},
  series       = {Proceedings of Machine Learning Research},
  volume       = {267},
  publisher    = {{PMLR} / OpenReview.net},
  year         = {2025},
  url          = {https://proceedings.mlr.press/v267/guo25n.html},
  bibsource    = {dblp computer science bibliography, https://dblp.org}
}

@inproceedings{Li0N25,
  author       = {Ziyang Li and
                  Saikat Dutta and
                  Mayur Naik},
  title        = {{IRIS:} LLM-Assisted Static Analysis for Detecting Security Vulnerabilities},
  booktitle    = {The Thirteenth International Conference on Learning Representations,
                  {ICLR} 2025, Singapore, April 24-28, 2025},
  publisher    = {OpenReview.net},
  year         = {2025},
  url          = {https://openreview.net/forum?id=9LdJDU7E91},
  bibsource    = {dblp computer science bibliography, https://dblp.org}
}

@inproceedings{nuseibeh2000requirements,
  title={Requirements engineering: a roadmap},
  author={Nuseibeh, Bashar and Easterbrook, Steve},
  booktitle={Proceedings of the Conference on the Future of Software Engineering},
  pages={35--46},
  year={2000}
}

@inproceedings{guo2017semantically,
  title={Semantically enhanced software traceability using deep learning techniques},
  author={Guo, Jin and Cheng, Jinghui and Cleland-Huang, Jane},
  booktitle={2017 IEEE/ACM 39th International Conference on Software Engineering (ICSE)},
  pages={3--14},
  year={2017},
  organization={IEEE}
}

@inproceedings{PanditaXZXOP12,
  author       = {Rahul Pandita and
                  Xusheng Xiao and
                  Hao Zhong and
                  Tao Xie and
                  Stephen Oney and
                  Amit M. Paradkar},
  editor       = {Martin Glinz and
                  Gail C. Murphy and
                  Mauro Pezz{\`{e}}},
  title        = {Inferring method specifications from natural language {API} descriptions},
  booktitle    = {34th International Conference on Software Engineering, {ICSE} 2012,
                  June 2-9, 2012, Zurich, Switzerland},
  pages        = {815--825},
  publisher    = {{IEEE} Computer Society},
  year         = {2012},
  url          = {https://doi.org/10.1109/ICSE.2012.6227137},
  doi          = {10.1109/ICSE.2012.6227137},
  bibsource    = {dblp computer science bibliography, https://dblp.org}
}

@misc{cve,
  title={Common Vulnerabilities and Exposures ({CVE})},
  author={{MITRE}},
  year={2026},
  note={\url{https://www.cve.org}}
}

@misc{nvd,
  title={National Vulnerability Database ({NVD})},
  author={{National Institute of Standards and Technology}},
  year={2026},
  note={\url{https://nvd.nist.gov}}
}

@misc{ghsa,
  title={{GitHub} Advisory Database},
  author={{GitHub}},
  year={2026},
  note={\url{https://github.com/advisories}}
}

@misc{github,
  title={{GitHub}},
  author={{GitHub}},
  year={2026},
  note={\url{https://github.com}}
}

@inproceedings{dong2019towards,
  title={Towards the detection of inconsistencies in public security vulnerability reports},
  author={Dong, Ying and Guo, Wenbo and Chen, Yueqi and Xing, Xinyu and Zhang, Yuqing and Wang, Gang},
  booktitle={28th USENIX security symposium (USENIX Security 19)},
  pages={869--885},
  year={2019}
}

@inproceedings{MuCYHXMW18,
  author       = {Dongliang Mu and
                  Alejandro Cuevas and
                  Limin Yang and
                  Hang Hu and
                  Xinyu Xing and
                  Bing Mao and
                  Gang Wang},
  editor       = {William Enck and
                  Adrienne Porter Felt},
  title        = {Understanding the Reproducibility of Crowd-reported Security Vulnerabilities},
  booktitle    = {27th {USENIX} Security Symposium, {USENIX} Security 2018, Baltimore,
                  MD, USA, August 15-17, 2018},
  pages        = {919--936},
  publisher    = {{USENIX} Association},
  year         = {2018},
  url          = {https://www.usenix.org/conference/usenixsecurity18/presentation/mu},
  bibsource    = {dblp computer science bibliography, https://dblp.org}
}

@inproceedings{WangLDN26,
  author       = {Claire Wang and
                  Ziyang Li and
                  Saikat Dutta and
                  Mayur Naik},
  editor       = {Carl Vondrick and
                  Bharath Hariharan and
                  Colin Raffel and
                  Lerrel Pinto and
                  Diyi Yang and
                  Aleksandra Faust},
  title        = {QLCoder: {A} Query Synthesizer For Static Analysis of Security Vulnerabilities},
  booktitle    = {The Fourteenth International Conference on Learning Representations,
                  {ICLR} 2026, Rio de Janeiro, Brazil, April 23-27, 2026},
  publisher    = {proceedings.iclr.cc},
  year         = {2026},
  url          = {https://proceedings.iclr.cc/paper\_files/paper/2026/hash/2adf01ab15adde8820622f7f24bd516b-Abstract-Conference.html},
  bibsource    = {dblp computer science bibliography, https://dblp.org}
}

@article{wu2026history,
  title={The History Is the Detector: Executing CVE Patch History, End-to-End},
  author={Wu, Qiushi and Eykholt, Kevin and Park, Youngja and Shu, Xiaokui and Kirat, Dhilung and Schales, Douglas Lee and Molloy, Ian},
  journal={arXiv preprint arXiv:2609.05335},
  year={2026}
}

@article{du2026vul,
  title={Vul-rag: Enhancing llm-based vulnerability detection via knowledge-level rag},
  author={Du, Xueying and Zheng, Geng and Wang, Kaixin and Zou, Yi and Wang, Yujia and Deng, Wentai and Feng, Jiayi and Liu, Mingwei and Chen, Bihuan and Peng, Xin and others},
  journal={ACM Transactions on Software Engineering and Methodology},
  volume={35},
  number={10},
  pages={1--25},
  year={2026},
  publisher={ACM New York, NY}
}

@inproceedings{clear2026,
author = {Yun, Sungju and Hwang, Sijune and Lee, Yeonjoon and Kang, Kyungtae and Park, Sungbin},
title = {CLEAR: Causal Context-Based Agentic Reasoning for Vulnerability Detection},
year = {2026},
isbn = {9798400728822},
publisher = {Association for Computing Machinery},
address = {New York, NY, USA},
url = {https://doi.org/10.1145/3832783.3837523},
doi = {10.1145/3832783.3837523},
booktitle = {Proceedings of the 41st IEEE/ACM International Conference on Automated Software Engineering},
pages = {2882--2894},
numpages = {13},
location = {Munich, Germany},
series = {ASE '26}
}

@misc{anthropic2026claudecode,
  title={{Claude Code}},
  author={{Anthropic}},
  year={2026},
  note={\url{https://claude.com/product/claude-code}}
}

@misc{anthropic2025securityreviewrepo,
  title={{claude-code-security-review}},
  author={{Anthropic}},
  year={2026},
  note={\url{https://github.com/anthropics/claude-code-security-review}}
}

@misc{anthropic2026sonnet5,
  title={Introducing {Claude Sonnet 5}},
  author={{Anthropic}},
  year={2026},
  month={jun},
  note={\url{https://www.anthropic.com/news/claude-sonnet-5}}
}

@misc{cve202143820,
  title={{CVE-2021-43820}},
  author={{NIST}},
  year={2021},
  note={\url{https://nvd.nist.gov/vuln/detail/CVE-2021-43820}}
}

@misc{cve202236043,
  title={{CVE-2022-36043}},
  author={{NIST}},
  year={2022},
  note={\url{https://nvd.nist.gov/vuln/detail/CVE-2022-36043}}
}

@misc{cve202625714,
  title={{CVE-2026-25714}},
  author={{NIST}},
  year={2026},
  note={\url{https://nvd.nist.gov/vuln/detail/CVE-2026-25714}}
}

@misc{cve202662683,
  title={{CVE-2026-62683}},
  author={{NIST}},
  year={2026},
  note={\url{https://nvd.nist.gov/vuln/detail/CVE-2026-62683}}
}

@misc{cve202640252,
  title={{CVE-2026-40252}},
  author={{NIST}},
  year={2026},
  note={\url{https://nvd.nist.gov/vuln/detail/CVE-2026-40252}}
}

@misc{anthropic2026opus5,
  title={Introducing {Claude Opus 5}},
  author={{Anthropic}},
  year={2026},
  month={jul},
  note={\url{https://www.anthropic.com/news/claude-opus-5}}
}

@misc{bedrock,
  title={{Amazon Bedrock}},
  author={{Amazon Web Services}},
  year={2026},
  note={\url{https://aws.amazon.com/bedrock/}}
}

@misc{openai2026gpt56,
  title={Previewing {GPT-5.6 Sol}},
  author={{OpenAI}},
  year={2026},
  month={jun},
  note={\url{https://openai.com/index/previewing-gpt-5-6-sol/}}
}

@misc{joern,
  title={{Joern}: The Bug Hunter's Workbench},
  author={{Joern}},
  year={2026},
  note={\url{https://joern.io}}
}

@inproceedings{PhamNNN10,
  author       = {Nam H. Pham and
                  Tung Thanh Nguyen and
                  Hoan Anh Nguyen and
                  Tien N. Nguyen},
  editor       = {Charles Pecheur and
                  Jamie Andrews and
                  Elisabetta Di Nitto},
  title        = {Detection of recurring software vulnerabilities},
  booktitle    = {{ASE} 2010, 25th {IEEE/ACM} International Conference on Automated
                  Software Engineering, Antwerp, Belgium, September 20-24, 2010},
  pages        = {447--456},
  publisher    = {{ACM}},
  year         = {2010},
  url          = {https://doi.org/10.1145/1858996.1859089},
  doi          = {10.1145/1858996.1859089},
  bibsource    = {dblp computer science bibliography, https://dblp.org}
}

@inproceedings{neuhaus2007predicting,
  title={Predicting vulnerable software components},
  author={Neuhaus, Stephan and Zimmermann, Thomas and Holler, Christian and Zeller, Andreas},
  booktitle={Proceedings of the 14th ACM conference on Computer and communications security},
  pages={529--540},
  year={2007}
}

@article{guo2022detecting,
  title={Detecting and augmenting missing key aspects in vulnerability descriptions},
  author={Guo, Hao and Chen, Sen and Xing, Zhenchang and Li, Xiaohong and Bai, Yude and Sun, Jiamou},
  journal={ACM Transactions on Software Engineering and Methodology (TOSEM)},
  volume={31},
  number={3},
  pages={1--27},
  year={2022},
  publisher={ACM, New York, NY}
}

@inproceedings{schloegel2025confusing,
  title={Confusing value with enumeration: Studying the use of $\{$CVEs$\}$ in academia},
  author={Schloegel, Moritz and Klischies, Daniel and Koch, Simon and Klein, David and Gerlach, Lukas and Wessels, Malte and Trampert, Leon and Johns, Martin and Vanhoef, Mathy and Schwarz, Michael and others},
  booktitle={34th USENIX Security Symposium (USENIX Security 25)},
  pages={2887--2906},
  year={2025}
}

@article{abs-2605-20051,
  author       = {Tian Dong and
                  Yanjun Chen and
                  Shoufeng Zhang and
                  Huaien Zhang and
                  Yunlong Lyu and
                  Keke Lian and
                  Dong Zhang and
                  Shaofeng Li and
                  Hao Chen},
  title        = {Hunting Vulnerability Variants in {AI} Infra: Measurement and Reference-Driven
                  Detection},
  journal      = {CoRR},
  volume       = {abs/2605.20051},
  year         = {2026},
  url          = {https://doi.org/10.48550/arXiv.2605.20051},
  doi          = {10.48550/ARXIV.2605.20051},
  eprinttype   = {arXiv},
  eprint       = {2605.20051},
  bibsource    = {dblp computer science bibliography, https://dblp.org}
}

@article{onebughundredsbehind,
  author       = {Qiushi Wu and
                  Yue Xiao and
                  Dhilung Kirat and
                  Kevin Eykholt and
                  Jiyong Jang and
                  Douglas Lee Schales},
  title        = {One Bug, Hundreds Behind: LLMs for Large-Scale Bug Discovery},
  journal      = {CoRR},
  volume       = {abs/2510.14036},
  year         = {2025},
  url          = {https://doi.org/10.48550/arXiv.2510.14036},
  doi          = {10.48550/ARXIV.2510.14036},
  eprinttype   = {arXiv},
  eprint       = {2510.14036},
  bibsource    = {dblp computer science bibliography, https://dblp.org}
}

@misc{ctags,
  title={Universal Ctags},
  author={{Universal Ctags Team}},
  year={2026},
  note={\url{https://github.com/universal-ctags/ctags}}
}

@misc{anthropic2026agentsdk,
  title={{Claude Agent SDK}},
  author={{Anthropic}},
  year={2026},
  note={\url{https://github.com/anthropics/claude-agent-sdk-python}}
}

@misc{boto3,
  title={{Boto3}: The {AWS} {SDK} for {Python}},
  author={{Amazon Web Services}},
  year={2026},
  note={\url{https://github.com/boto/boto3}}
}

@misc{openai2026pythonsdk,
  title={{OpenAI Python} {SDK}},
  author={{OpenAI}},
  year={2026},
  note={\url{https://github.com/openai/openai-python}}
}

@article{pedregosa2011scikit,
  title={Scikit-learn: Machine learning in Python},
  author={Pedregosa, Fabian and Varoquaux, Ga{\"e}l and Gramfort, Alexandre and Michel, Vincent and Thirion, Bertrand and Grisel, Olivier and Blondel, Mathieu and Prettenhofer, Peter and Weiss, Ron and Dubourg, Vincent and others},
  journal={the Journal of machine Learning research},
  volume={12},
  pages={2825--2830},
  year={2011},
  publisher={JMLR. org}
}

@article{merkel2014docker,
  title={Docker: lightweight linux containers for consistent development and deployment},
  author={Merkel, Dirk and others},
  journal={Linux j},
  volume={239},
  number={2},
  pages={2},
  year={2014}
}

@inproceedings{hsieh2024ruler,
  title={{RULER}: What's the Real Context Size of Your Long-Context Language Models?},
  author={Hsieh, Cheng-Ping and Sun, Simeng and Kriman, Samuel and Acharya, Shantanu and Rekesh, Dima and Jia, Fei and Zhang, Yang and Ginsburg, Boris},
  booktitle={First Conference on Language Modeling (COLM)},
  year={2024}
}

@misc{openai2026codexsecurityrepo,
  title={{Codex Security}},
  author={{OpenAI}},
  year={2026},
  note={\url{https://github.com/openai/codex-security}}
}

@misc{google2023ups,
  title={The Ups and Downs of 0-days: A Year in Review of 0-days Exploited In-the-Wild in 2022},
  author={{Google}},
  year={2023},
  month={jul},
  note={\url{https://security.googleblog.com/2023/07/the-ups-and-downs-of-0-days-year-in.html}}
}

@misc{snyk2018zipslip,
  title={{Zip Slip} Vulnerability},
  author={{Snyk}},
  year={2018},
  month={jun},
  note={\url{https://security.snyk.io/research/zip-slip-vulnerability}}
}

@misc{bigsleep2024naptime,
  title={From {Naptime} to {Big Sleep}: Using Large Language Models to Catch Vulnerabilities in Real-World Code},
  author={{Big Sleep Team}},
  year={2024},
  month={nov},
  note={\url{https://projectzero.google/2024/10/from-naptime-to-big-sleep.html}}
}

@inproceedings{yamaguchi2012generalized,
  title={Generalized Vulnerability Extrapolation Using Abstract Syntax Trees},
  author={Yamaguchi, Fabian and Lottmann, Markus and Rieck, Konrad},
  booktitle={Proceedings of the 28th Annual Computer Security Applications Conference (ACSAC)},
  pages={359--368},
  year={2012}
}

@misc{capec,
  title={Common Attack Pattern Enumeration and Classification ({CAPEC})},
  author={{MITRE}},
  year={2026},
  note={\url{https://capec.mitre.org}}
}

@article{parnas1972criteria,
  title={On the criteria to be used in decomposing systems into modules},
  author={Parnas, David Lorge},
  journal={Communications of the ACM},
  volume={15},
  number={12},
  pages={1053--1058},
  year={1972},
  publisher={ACm, New York, NY, USA}
}

@article{stevens1974structured,
  title={Structured design},
  author={Stevens, Wayne P. and Myers, Glenford J. and Constantine, Larry L.},
  journal={IBM systems journal},
  volume={13},
  number={2},
  pages={115--139},
  year={1974},
  publisher={IBM}
}

@inproceedings{yang2025knighter,
  title={Knighter: Transforming static analysis with llm-synthesized checkers},
  author={Yang, Chenyuan and Zhao, Zijie and Xie, Zichen and Li, Haoyu and Zhang, Lingming},
  booktitle={Proceedings of the ACM SIGOPS 31st Symposium on Operating Systems Principles},
  pages={655--669},
  year={2025}
}

@article{shakevsky2026antiproof,
  title={Antiproof: Synthesizing Vulnerability Detectors and Proofs of Exploitability},
  author={Shakevsky, Alon and Villa, Corban and Stoica, Ion and Popa, Raluca Ada},
  journal={arXiv preprint arXiv:2607.12316},
  year={2026}
}

@inproceedings{chen2026patch,
  title={$\{$Patch-Guided$\}$ Vulnerability Detection: Extracting Java $\{$API$\}$ Security Rules via $\{$Attack--Defense$\}$$\{$Cross-Analysis$\}$},
  author={Chen, Bofei and Liao, Shuang and Zhang, Lei and Zhang, Chibin and Payer, Mathias and Zhang, Yuan},
  booktitle={35th USENIX Security Symposium (USENIX Security 26)},
  pages={1847--1866},
  year={2026}
}

@inproceedings{lin2026bugauditor,
  title={$\{$BugAuditor$\}$: Detecting Bugs via Inconsistent Defensive Code Auditing},
  author={Lin, Miaoqian and Chen, Kai and Chen, Hao},
  booktitle={35th USENIX Security Symposium (USENIX Security 26)},
  pages={4011--4030},
  year={2026}
}

@inproceedings{wu2026mulvul,
  title={Mulvul: Retrieval-augmented multi-agent code vulnerability detection via cross-model prompt evolution},
  author={Wu, Zihan and Xu, Jie and Peng, Yun and Chong, Chun Yong and Jia, Xiaohua},
  booktitle={Proceedings of the 64th Annual Meeting of the Association for Computational Linguistics (Volume 1: Long Papers)},
  pages={8660--8673},
  year={2026}
}

@article{sun2024llm4vuln,
  title={Llm4vuln: A unified evaluation framework for decoupling and enhancing llms' vulnerability reasoning},
  author={Sun, Yuqiang and Wu, Daoyuan and Xue, Yue and Liu, Han and Ma, Wei and Zhang, Lyuye and Liu, Yang and Li, Yingjiu},
  journal={arXiv preprint arXiv:2401.16185},
  year={2024}
}

@article{hou2026revelio,
  title={Revelio: Cost-Efficient Agentic Memory Safety Vulnerability Detection For Repository-Scale Codebases},
  author={Hou, Yiwei and Wang, Hao and Lyu, Muxi and Momeu, Marius and Nguyen, Eric and Yang, Taige and Sen, Koushik and Song, Dawn and Wagner, David},
  journal={arXiv preprint arXiv:2606.22263},
  year={2026}
}

@inproceedings{li2026detecting,
  title={Detecting Privilege Escalation in Polyglot Microservices via Agentic Program Analysis},
  author={Li, Penghui and Chong, Hong Yau and Cao, Yinzhi and Yang, Junfeng},
  booktitle={2026 IEEE Symposium on Security and Privacy (SP)},
  pages={1747--1765},
  year={2026},
  organization={IEEE}
}

@inproceedings{xu2026global,
  title={Global-View Reasoning with {LLMs} for Real-World Vulnerability Detection},
  author={Xu, Xiaozhen and Tao, Chaoran and Yang, Guangliang and Guo, Xinming and Li, Can and Bai, Yangshuo and Wang, Yi},
  booktitle={33rd ACM Conference on Computer and Communications Security (CCS)},
  year={2026},
  address={The Hague, Netherlands},
  publisher={ACM},
}
